\documentclass[a4paper,11pt]{article}

\usepackage{jheppub} 

\usepackage{amsmath,epsfig}
\usepackage{amssymb,amsfonts}
\usepackage{latexsym}
\usepackage[latin1]{inputenc}
\usepackage[T1]{fontenc}
\usepackage[english]{babel}
\usepackage{slashed}
\usepackage{empheq}
\numberwithin{equation}{section}
\usepackage{dsfont}
\usepackage{cancel}
\usepackage{accents}
\usepackage{subeqnarray}
\usepackage{xcolor}

\usepackage{graphicx}
\usepackage{physics}
\usepackage{comment}
\usepackage{mdframed}
\usepackage{lipsum}
\usepackage{lmodern}  
\usepackage{orcidlink} 
\usepackage{longtable}
\usepackage{color}
\usepackage{tensor}
\usepackage[mathscr]{euscript}
\usepackage{multicol}

\newcommand{\authorsize}{\fontsize{9.6}{12}\selectfont}

\newcommand\beq{\begin{equation}}
\newcommand\eeq{\end{equation}}
\newcommand\bal{\begin{aligned}}
\newcommand\eal{\end{aligned}}

\def\i{{(\rm i)}}
\def\j{{(\rm j)}}
\def\k{{(\rm k)}}

\def\si{{\rm i}}
\def\sj{{\rm j}}
\def\sk{{\rm k}}

\def\ua{{(\scalebox{0.5}{$\uparrow$})}}
\def\da{{(\scalebox{0.5}{$\downarrow$})}}
\def\uda{{(\scalebox{0.5}{$\uparrow \downarrow$})}}

\def\sua{{\scalebox{0.8}{$\uparrow$}}}
\def\sda{{\scalebox{0.8}{$\downarrow$}}}

\def\mA{\mathbb A}
\def\mF{\mathbb F}

\title{\textbf{Boundary interactions in bilayer fractional quantum Hall systems from a doubled Nappi-Witten Chern-Simons Theory}}

\author[a]{{\authorsize Young-Kwon Han\orcidlink{0000-0002-8658-3715},}}
\author[b]{{\authorsize Giandomenico Palumbo\orcidlink{0000-0003-1303-1247},}}
\author[c]{{\authorsize Arash Ranjbar\orcidlink{0000-0002-9571-2769},}}
\author[a,d]{{\authorsize and Patricio Salgado-Rebolledo\orcidlink{0000-0001-6832-6785}}}

\affiliation[a]{Asia Pacific Center for Theoretical Physics (APCTP), Pohang, Gyeongbuk~37673, Korea}

\affiliation[b]{CFisUC, Department of Physics, University of Coimbra, Rua Larga, 3004-516 Coimbra, Portugal}

\affiliation[c]{University of Rijeka, Faculty of Physics, Radmile Matej\v ci\'c 2, 51000 Rijeka, Croatia}

\affiliation[d]{Department of Physics, POSTECH, Pohang, Gyeongbuk~37673, Korea}

\emailAdd{youngkwon.han@apctp.org, 
giandomenico.palumbo@gmail.com, 
aranjbar@phy.uniri.hr, 
salgado.rebolledo@apctp.org}

\abstract{We derive the boundary interactions of Abelian bilayer Fractional quantum Hall states from a generalization of the extended Nappi-Witten geometry previously introduced for single-layer Laughlin states, in which each layer carries its own gauge connection. We show that diagonal boundary conditions give rise to two co-propagating chiral bosons coupled through the bulk, whereas suitable mixed boundary conditions allow for counter-propagating normal modes and generate exactly marginal interlayer density-density interactions in the boundary Hamiltonian, even when the bulk interlayer pairing vanishes. Within our boundary ansatz, time reversal implemented through the exchange of the two layers requires opposite chiralities and the resulting edge theory coincides in form, at the Gaussian level, with the interacting edge theory proposed for half-integer fractional quantum spin Hall insulators. Our results open the way to a bulk geometric description of interacting edges in time-reversal-invariant fractional topological phases.}


\begin{document} 

\makeatletter
\newtoks\savedauthors
\savedauthors=\auth@toks
\auth@toks={%
  \makebox[\textwidth][l]{\the\savedauthors}%
}
\makeatother

\maketitle
\flushbottom

\section{Introduction}

The bulk-edge correspondence in topological phases of matter dictates the presence of topologically protected gapless boundary states associated with gapped bulk states \cite{Qi:2010qag,Kane}. This well known paradigm has a natural generalization in strongly interacting phases, such as fractional quantum Hall (FQH) states, whose gapless edge modes are described by chiral Luttinger liquids \cite{Wen:1990se,Wen:1992vi,Tong:2016kpv}. In the Abelian case, the dynamics of the edge modes can be described by first-order actions for chiral bosons \cite{Floreanini:1987as}. In multi-component Abelian FQH states, both the bulk topological order and the boundary theory are encoded in the $K$-matrix Chern-Simons theory \cite{Wen:1992uk,Wen:1995qn}. This is a particular case of a more general correspondence, namely the fact that a Chern-Simons theory defined on a manifold with boundary induces a chiral Wess-Zumino-Witten (WZW) model on the boundary \cite{Witten:1988hf,Elitzur:1989nr}. The relation between bulk and boundary theories in FQH states can also be understood in terms of anomaly inflow (see \cite{Arouca:2022psl} for a review).

Bilayer quantum Hall systems represent a paradigmatic example of
multi-component states, in which interlayer correlations give rise
to exciton condensation \cite{Eisenstein,Yang2,West}. When each layer supports a single chiral mode, the two edge modes
can be either co-propagating or counter-propagating. The former
arise naturally in bilayer Laughlin states with the same chirality
and in a class of Halperin states. Their dynamics in the presence
of interlayer interactions and electron tunneling has been studied
in \cite{NomuraYoshioka1999,NaudPryadkoSondhi2000,
NaudPryadkoSondhi2001}, while a derivation of their edge theory
from the Chern-Simons description of the bulk was provided in
\cite{Orgad2007}. Of particular interest is the $(331)$ Halperin
state at filling fraction $\nu=1/2$, whose edge theory has been
studied in connection with the tunneling-driven transition to the
Moore-Read Pfaffian state \cite{ZhuLiuHaldaneSheng2016} and,
more recently, in the context of layer-resolved transport
\cite{LiuLiFeldman2026}.

When the two components instead support FQH states of opposite
chirality, as for electrons with opposite spin, the bilayer
becomes a time-reversal-invariant topological liquid described
by a doubled Chern-Simons theory
\cite{BernevigZhang2006,Marzuoli2012}.

Chiral-antichiral pairs of this kind model fractional topological insulators with Abelian and non-Abelian excitations \cite{LevinStern2009,Santos_2011,Cappelli2015}, including fractional quantum spin Hall (FQSH) states, for which transport evidence has recently been reported in twisted bilayer MoTe$_2$ \cite{Kang2024}. In the Abelian case, a general classification of time-reversal-invariant fractional topological insulators and a criterion for the protection of their edge modes were obtained within the Chern-Simons formulation in \cite{LevinStern2012}.

In this case, the edge supports counter-propagating modes, and its physics is much richer than in the chiral case. In fact, density-density interactions between these modes continuously renormalize their velocities and scaling dimensions, which leads, for instance, to a non-universal Hall conductance at the clean edge of the $\nu=2/3$ state \cite{KaneFisherPolchinski1994}. Similarly, interactions turn the edge states of two-dimensional topological insulators into a helical Luttinger liquid \cite{WuBernevigZhang2006,XuMoore2006,Menezes2017}.

Counter-propagating edge modes, including combinations of
fractional and integer quantum Hall edge states, have also
been observed in graphene electron-hole bilayers
\cite{SanchezYamagishi2017}, while counter-propagating fractional
edge modes have been predicted in mirror-symmetric Dirac
semimetals \cite{Barlas2018}. The possibility of gapping the edge
modes of bilayer FQH states with opposite chiralities through
proximity to a superconductor has been investigated numerically
in \cite{Repellin2018}. Counter-propagating edge modes are not
exclusive to fractional phases, as they also arise in the
bosonic integer quantum Hall effect \cite{SenthilLevin2013}.

Besides their topological features, FQH states have very relevant geometric properties. Their response to spatial curvature is encoded in the Wen-Zee term \cite{Wen:1992ej}, which determines the shift and is closely related to the Hall viscosity \cite{Avron1995,Read2009,HoyosSon2012}, while the gravitational Chern-Simons term receives a contribution from the framing anomaly \cite{Gromov2015}. Moreover, the incompressible fluid supports an emergent unimodular spatial metric, which describes the local shape of the electron correlations \cite{Haldane2011} and naturally leads to a bimetric theory of the gapped spin-2 collective mode \cite{GromovSon2017}. The non-relativistic general coordinate invariance of these systems also makes Newton-Cartan geometry well suited for their effective field theory \cite{Son2013NewtonCartan}.

More general geometric effective theories of non-relativistic
topological phases, including couplings to background vielbeins
and spin connections, were developed in \cite{BradlynRead2015}.
The role of Galilean invariance in the dynamics of quantum Hall
edges was studied in \cite{Moroz2015Galilean}, while the geometric
boundary responses associated with the bulk Wen-Zee terms were
analyzed in \cite{Gromov2016Boundary}.

In this context, Chern-Simons theories based on non-semisimple extensions of spacetime symmetry algebras offer a unified geometric framework for FQH states. In particular, for the Laughlin states, the Hall, Wen-Zee and gravitational Chern-Simons terms follow from a single Chern-Simons theory \cite{Salgado-Rebolledo:2021wtf} whose gauge connection takes values in an extension of the Nappi-Witten algebra \cite{NappiWitten1993,FigueroaOFarrillStanciu2000}. The WZW model induced on the boundary then reduces to the chiral
boson of the edge. A relativistic counterpart of this construction
is based on the Maxwell algebra
\cite{BacryCombeRichard1970,Schrader1972}, a non-central extension
of the Poincar\'e algebra. The corresponding Chern-Simons theory
gives rise to a relativistic version of the Wen-Zee term in the
description of quantum Hall states on the gapped surface of
three-dimensional topological insulators \cite{Palumbo2017Maxwell} (see also \cite{DurkaKowalskiGlikman2019}).
The role of Wen--Zee-type couplings in the Wald entropy of
three-dimensional gravity has also been explored recently
\cite{Bhatia2026WenZee}.\footnote{The Nappi-Witten algebra also plays an important role in the Chern-Simons formulation of three-dimensional Galilean gravity, including its AdS$_3$ version, also known as Newton-Hooke gravity
\cite{PapageorgiouSchroers2009,PapageorgiouSchroers2010,HartongLeiObers2016}.
Indeed, the doubly extended Newton--Hooke algebra can be written as the direct sum of two copies of the Nappi--Witten algebra
\cite{AlvarezGomisKamimuraPlyushchay2007,
AlvarezGomisKamimuraPlyushchay2008} (see also
\cite{HartongLeiObersOling2018,JoungLi2018,
PenafielSalgadoRebolledo2019,ConchaRodriguez2019,
ConchaIpinzaRaveraRodriguez2021} for related constructions). Interestingly, it has recently been shown in
\cite{AvilesFuentealbaHidalgoRodriguez2026} that the asymptotic symmetry algebra of Galilean AdS$_3$ gravity is given by two copies of an infinite-dimensional extension of the Maxwell algebra in
$2+1$ dimensions \cite{CarocaConchaRodriguezSalgadoRebolledo2018,
ConchaMerinoMiskovicRodriguezSalgadoRebolledoValdivia2018,
SalgadoRebolledo2019Maxwell,HofenstockSalgadoRebolledo2026}.} Non-relativistic geometric methods have been further applied to the non-Abelian Moore-Read state \cite{Moore}, through a supergeometry consistent with a supersymmetric description of its edge modes \cite{Yang,Salgado-Rebolledo:2021nfj,Nguyen:2022khy}, and to the massive higher-spin fields that emerge in $p$-atic Hall phases \cite{Bergshoeff2024HigherSpin}. 

Despite this progress, the geometric description of multi-component FQH states, and in particular of the interactions among their edge modes, is much less understood. In the $K$-matrix description, these interactions enter through the edge velocities, which the bulk effective theory does not determine \cite{Wen:1995qn}. The main goal of our work is to show that, in bilayer FQH systems, the interlayer boundary interactions can be derived from a generalization of the extended Nappi-Witten geometry of \cite{Salgado-Rebolledo:2021wtf}. Here, each layer is described by its own copy of the underlying algebra, with its own spatial frame and spin connection. Bulk interlayer couplings are encoded in the off-diagonal pairings of the invariant bilinear form of the doubled algebra, which involve the rotation and $\mathfrak u(1)$ generators. As we will show, mixed boundary conditions can nevertheless generate interlayer interactions even when these bulk pairings vanish. 

In Section~\ref{sec:CS}, we show that, for flat spin connections, the Chern-Simons theory reduces to an Abelian bilayer $K$-matrix theory with the same structure as the one employed for the exciton superfluid phase of quantum Hall bilayers \cite{Zhu:2018cio}.

In Section~\ref{sec:Bdy_Action}, we derive the corresponding boundary theories. Firstly, we impose diagonal boundary conditions, which act on each layer separately. The bulk theory then induces two chiral WZW models based on the extended Nappi-Witten group, coupled through the interlayer pairings, whose presence forces the two layers to share the same velocity for the boundary variation to be integrable. These integrability conditions are necessary to guarantee a well-defined variational principle of the bulk action. Through a parametrization of the group elements, in the spirit of the Liouville reduction of AdS$_3$ gravity \cite{Coussaert1995}, these models reduce to two co-propagating chiral bosons with a bilinear interlayer coupling. We show that the resulting boundary action reproduces the quadratic edge theory of Halperin states discussed in \cite{NaudPryadkoSondhi2000,NaudPryadkoSondhi2001} for co-propagating modes with equal propagation velocities. Secondly, we impose mixed boundary conditions, in which the temporal component of the gauge connection of each layer depends on the spatial components of both layers through a velocity matrix. We show that integrability constrains both the invariant bilinear form and the velocity matrix. The reduced edge theory then consists of two chiral fields with an effective kinetic matrix and a non-diagonal velocity matrix, whose normal modes can propagate in opposite directions. Importantly, within this Gaussian theory, these boundary conditions act as exactly marginal current-current deformations, which describe interlayer density-density interactions and do not require any bulk interlayer pairing.

In Section~\ref{sec:physical_interpretation}, we finally analyze time-reversal symmetry. We show that a time-reversal transformation of the edge theory must extend to an anti-isometry of this bilinear form, which requires a balanced signature and excludes the branch with mixing velocities of the same sign. Within our boundary ansatz, its realization through the direct exchange of the two Nappi-Witten copies requires opposite bilinear forms, and hence opposite chiralities, on the two layers, together with vanishing interlayer pairings in the presence of propagating edge modes. Nonzero mixing velocities remain allowed and generate two interacting counter-propagating modes. In the Abelian sector, time-reversal invariance further requires vanishing pure charge and spin Chern-Simons responses, while it allows a mixed charge-spin response of BF type. The resulting edge theory coincides in form, at the Gaussian level, with the theory of a single pair of charged counter-propagating bosons that describes the fixed point reached by half-integer FQSH edges for strong spin-conserving interactions \cite{May-Mann2024}. The bulk conditions agree with those of time-reversal-symmetric Chern-Simons theories of fractional incompressible liquids \cite{Santos_2011}. 

A complete identification of the compact edge theory also involves the global structure of the gauge group and the compactification lattice of the edge fields, which we discuss in Appendix~\ref{app:interpret_global}. A detailed discussion of the possibility of diagonalization of the boundary action and the corresponding effect on the compactification lattice is provided in Appendix~\ref{app:general_chiral_diagonalization}.

Our results provide a novel interplay between geometry and topology in bilayer FQH states, and open the way to a bulk geometric approach to interacting edges in time-reversal-invariant fractional topological phases, including FQSH insulators.

\section{Double Chern-Simons theory}\label{sec:CS}

We describe the bilayer system by two copies of the Nappi-Witten algebra extended by a $\mathfrak{u}(1)$ generator. The two layers are labeled by $\si=\sua,\sda$, and the nonvanishing commutation relations are
\beq \label{NWu12L}
\begin{array}{lll}
\left[ P_a^\i, P_b^\j\right]=-\delta^{\si\sj}\epsilon_{ab} T^\i ,\quad &
\left[ J^\i , P_a^\j\right]=\delta^{\si\sj}\epsilon_{a}^{\;\;b} P_b^\i ,\quad &
\left[ Y^\i, {\rm all}\right] =0 
 \end{array}
\eeq
A nondegenerate invariant bilinear form on the doubled algebra is denoted by $\Omega\equiv \langle ~~ \rangle$ and is specified by
\beq\label{InvTdoubleNW1}
\langle J^\i  J^\j \rangle=M^{\si\sj}, \quad \langle P_a^\i P_b^\j\rangle=\delta^{\si\sj}\mu_{1\i}\delta_{ab},\quad \langle  J^\i  T^\j \rangle=-\delta^{\si\sj}\mu_{1\i},
\end{equation}
where
\beq
M^{\si\sj}=\begin{pmatrix}
\mu_{0\ua}&\nu_0
\\
\nu_0&\mu_{0\da}
\end{pmatrix}.
\eeq
The remaining independent pairings involving the Abelian generators can be written as 
\beq\label{invtensor2L1}
\langle J^\i  Y^\j \rangle=\langle Y^\j  J^\i \rangle= C^{\si\sj} ,\qquad
\langle Y^\i Y^\j \rangle= D^{\si\sj}.
\eeq
with
\beq
C^{\si\sj}=\begin{pmatrix}
\rho_{0\ua}& c_1
\\
c_2&\rho_{0\da}
\end{pmatrix},\qquad
D^{\si\sj}=\begin{pmatrix}
\rho_{1\ua}& c_3
\\
 c_3&\rho_{1\da}
\end{pmatrix}
\eeq
It is convenient to introduce the new generators \cite{Salgado-Rebolledo:2021wtf}
\beq
Z^\i = Y^\i - \beta_\i J^\i.
\eeq
In this basis, the additional nonvanishing components of the invariant bilinear form are
\beq\label{InvTdoubleNW2}
\left\langle J^\i Z^\j\right\rangle=\left\langle Z^\j J^\i\right\rangle = N^{\si\sj} ,\qquad
\left\langle Z^\i T^\j \right\rangle = 
 \delta^{\si\sj} \beta_{\i}\mu_{1\i},\qquad
\left\langle Z^\i Z^\j \right\rangle = K^{\si\sj},
\eeq
where
\beq
N_{\si\sj}=
\begin{pmatrix}
\mu_{2\ua} & \nu_1 \\
\nu_2 & \mu_{2\da}
\end{pmatrix},\quad
K_{\si\sj}=
\begin{pmatrix}
\mu_{3\ua} & \nu_3 \\
\nu_3 & \mu_{3\da}
\end{pmatrix}.
\eeq
The coefficients are related to those of the original basis through
\beq
\bal
&\mu_{2\i}= \rho_{0\i}-\beta_\i\mu_{0\i},
\\
&\mu_{3\i}= \rho_{1\i}-2\beta_\i\rho_{0\i} + \beta_\i^2\mu_{0\i},
\\
&\nu_1= c_1 -\beta_\da \nu_0,
\\
&\nu_2= c_2 -\beta_\ua \nu_0,
\\
&\nu_3=c_3-\beta_\ua c_1-\beta_\da c_2 +\beta_\ua\beta_\da\nu_0 .
\eal
\eeq
The change of basis also modifies the commutation relations. In terms of the generators $\{J^\i,P_a^\i,T^\i,Z^\i\}$, the nonvanishing brackets become
\beq \label{DoubleExtNW}
\begin{array}{lll}
\left[ P_a^\i, P_b^\j\right]=-\delta^{\si\sj}\epsilon_{ab} T^\i ,\quad &
\left[ J^\i , P_a^\j\right]=\delta^{\si\sj}\epsilon_{a}^{\;\;b} P_b^\i ,\quad &
\left[ Z^\i , P_a^\j\right]=-\beta_{\i}\delta^{\si\sj}\epsilon_{a}^{\;\;b} P_b^\i .
\end{array}
\eeq

Using this algebra and its invariant bilinear form, we construct the Chern-Simons action
\beq\label{CSaction}
S=-\frac{k}{4\pi}\int \left\langle\mathbb A \wedge d \mathbb A+ \dfrac{2}{3} \mathbb A\wedge \mathbb A\wedge \mathbb A \right\rangle,
\eeq
where $k$ is the Chern-Simons level ($k>0$), and the gauge connection is
\beq\label{bilayerconnection}
\mathbb A=\sum_{\si=\sua,\sda}\left( \omega^\i  J^\i +e^{a\i} P_a^\i   + A^\i T^\i + a^\i Z^\i\right).
\eeq
Expanding the action in components yields
\beq
\bal
S=
&-\frac{k}{4\pi} \int\, \sum_{\si,\sj=\sua,\sda} 
\Bigg(
M^{\si\sj} \omega^\i \wedge d\omega^\j 
+ \left(N^{\si\sj} \omega^\i \wedge da^\j 
+ N^{\sj\si} a^\i \wedge d\omega^\j 
\right)
+
K^{\si\sj}  a^\i \wedge da^\j 
\Bigg)
\\&-\frac{k}{4\pi} \int \sum_{\si=\sua,\sda}\mu_{1\i}\Bigg(
 e^{a\i} \wedge \Big(de_a^\i+ \epsilon_{ab}e^{b\i} \wedge\left(\omega^\i-\beta_{\i} a^\i \right)\Big)
-2 A^\i \wedge d\left(\omega^\i-\beta_{\i} a^\i\right)\Bigg),
\eal
\eeq
The equation of motion for the spatial frame fields $e^{a\i}$ imposes the torsion constraint
\beq\label{fieleqseia}
de_a^\i+ \epsilon_{ab}e^{b\i} \wedge\left(\omega^\i-\beta_{\i} a^\i \right)=0.
\eeq
Upon imposing this constraint, the action reduces on shell to
\beq\label{curvedspacebilayerNOe}
\bal
S=
&-\frac{k}{4\pi}\sum_{\si,\sj=\sua,\sda}
\left(
M^{\si\sj} \int\, \omega^\i \wedge d\omega^\j 
+
\int\, 2 N^{\si\sj} a^\j \wedge d\omega^\i 
+
K^{\si\sj} \int\, a^\i \wedge da^\j 
\right)
\\
&+\frac{k}{2\pi}\sum_{\si=\sua,\sda}\mu_{1\i}\int  A^\i \wedge d\left(\omega^\i-\beta_{\i} a^\i\right).
\eal
\eeq

To connect this geometric construction with the $K$-matrix formulation of Abelian fractional quantum Hall states \cite{Wen:1992ej}, we specialize to a flat spin connection,
\beq
R^\i=d\omega^\i=0
\eeq
the action becomes
\beq\label{eq:Kmatrix_action}
S=-\frac{k}{4\pi}\sum_{\si,\sj=\sua,\sda}K^{\si\sj} \int\, a^\i \wedge da^\j -\frac{k}{2\pi}\sum_{\si=\sua,\sda} \mu_{1\i}\beta_\i \int  
A^\i \wedge da^\i .
\eeq
Up to an overall sign and the choice of normalization, this has the structure of the Abelian $K$-matrix Chern-Simons theory. In particular, an action of this form was used in \cite{Zhu:2018cio} to describe the exciton superfluid phase of a quantum Hall bilayer, with
\beq\label{111state}
K^{\si\sj}=\begin{pmatrix}
1&1\\1&1
\end{pmatrix},\qquad \mu_{1\ua}\beta_\ua=\mu_{1\da}\beta_\da = \frac{e}{4\pi}.
\eeq

Returning to the curved-space action \eqref{curvedspacebilayerNOe}, the fields $a^\i$ can be eliminated when $K^{\si\sj}$ is invertible. This excludes, in particular, the singular matrix associated with the $(111)$ state in Eq.~\eqref{111state}. Denoting the inverse matrix by $K^{-1}_{\si\sj}$,
\beq
\sum_\sk K^{-1}_{\si\sk} K^{\sk\sj}=\sum_\sk K^{\sj\sk} K^{-1}_{\sk\si}= \delta^\sj_\si,
\eeq
we may express the equations of motion for $a^\i$ as
\beq
da^\i = -\sum_\sk K^{-1}_{\si\sk}\left(\beta_\k\mu_{1\k} dA^\k + \sum_\sj N^{\sj\sk} d\omega^\j\right).
\eeq
Substituting these relations back into the action gives
\beq\label{curvedspacebilayerNOeNOa}
\bal
S=-\frac{k}{4\pi}&\sum_{\si,\sj=\sua,\sda}\int \Bigg[
\left(M-N K^{-1}N^T\right)_{\si\sj}\omega^\i \wedge d\omega^\j
\\&
-\mu_{1\i} \beta_\i \, K^{-1}_{\si\sj}\, \mu_{1\j}\beta_\j  A^\i \wedge d A^\j \\&
-2\mu_{1\i}\left(\beta_\i \sum_\sk N^{\sj\sk} K^{-1}_{\sk\si}+\delta^\sj_\si\right) A^\i \wedge d\omega^\j  
\Bigg].
\eal
\eeq
The resulting expression provides a bilayer extension of the geometric response action obtained in \cite{Salgado-Rebolledo:2021wtf}.

\section{Boundary action}\label{sec:Bdy_Action}

The edge dynamics are obtained by reducing the bulk Chern-Simons theory on a manifold with boundary. The resulting boundary action depends on the boundary conditions imposed on the gauge fields. We consider two configurations: diagonal boundary conditions and mixed boundary conditions. As we show below, these choices lead to different interlayer couplings and propagation structures for the edge modes.

To carry out the reduction, we separate the temporal and spatial components of the gauge connection,
\beq
\mA=\mA_\mu dx^\mu= \mA_t dt +\mA_i dx^i.
\eeq
After integrating by parts, the Chern-Simons action \eqref{CSaction} takes the form
\beq
S=\frac{k}{4\pi}\int d^3x \;\epsilon^{ij}\left\langle \mA_t \mF_{ij}- \mA_i \dot \mA_j\right\rangle
+B.
\eeq
Here $\epsilon^{ij}\equiv-\epsilon^{tij}$ and $B$ is a boundary contribution chosen to ensure a well-defined variational principle. Variation with respect to the spatial components $\mA_i$ gives
\beq
\delta S=-\frac{k}{2\pi} \int d^3 x \epsilon^{ij}
\left\langle
\left( D_i\mA_t  -\dot \mA_i  \right) \delta\mA_j 
\right\rangle
+\frac{k}{2\pi}\int ds_i \epsilon^{ij} \left\langle \mA_t \delta \mA_j\right\rangle
 + \delta B.
\eeq

\subsection{Standard theory: Diagonal boundary conditions}\label{sec:standard}
We first consider layers with the same induced orientation subjected to the diagonal boundary conditions on the boundary gauge fields. With $\epsilon^{r\phi}=1$, $ds_i=dt d\phi n_i$, and outward normal $n_i =(n_r,n_\phi)=(1,0)$, cancellation of the boundary variation requires
\beq\label{varBterm}
\delta B=- \frac{k}{2\pi}\int dt d\phi  \left\langle \mA_t\delta\mA_\phi \right\rangle .
\eeq
To distinguish the contributions from the two layers, we decompose the connection \eqref{bilayerconnection} as
\beq\label{bilayerconnection2}
\mA= \mA^\ua +\mA^\da,
\eeq
where
\beq\label{eq:connection_Liealgebra}
\mA^\i=\omega^\i  J^\i +e^{a\i} P_a^\i   + A^\i T^\i + a^\i Z^\i,
\eeq
denotes the connection associated with layer $\si$.
We impose the diagonal boundary conditions of the form
\beq\label{bcond}
\left(\mA_t^\i-v_\i \mA_\phi^\i\right)\bigg|_{\partial M}=0,
\eeq
with which the boundary term variation becomes \beq\label{eq:deltaB}
\bal
\delta B&=- \frac{k}{2\pi} \sum_{\si=\sua,\sda}v_\i\int dt d\phi\;\left\langle \mA_\phi^\i\delta\mA_\phi^\i \right\rangle\bigg|_{M,N,K=0} 
\\
&-\frac{k}{2\pi}\int dt d\phi\Bigg(
\mu_{0\ua} v_\ua \omega_\phi^\ua\delta \omega_\phi^\ua
+
\mu_{0\da} v_\da \omega_\phi^\da\delta \omega_\phi^\da
+
\nu_0 \left(v_\ua \omega_\phi^\ua\delta \omega_\phi^\da
+
v_\da \omega_\phi^\da\delta \omega_\phi^\ua\right)
\\
& +\mu_{3\ua} v_\ua a_\phi^\ua\delta a_\phi^\ua
+
\mu_{3\da} v_\da a_\phi^\da\delta a_\phi^\da
+
\nu_3 \left(v_\ua a_\phi^\ua\delta a_\phi^\da
+
v_\da a_\phi^\da\delta a_\phi^\ua\right)
\\[8pt]
&
+\mu_{2\ua} v_\ua\left( \omega_\phi^\ua\delta a_\phi^\ua
+a_\phi^\ua\delta \omega_\phi^\ua
\right)
+
\mu_{2\da} v_\da\left( \omega_\phi^\da\delta a_\phi^\da
+a_\phi^\da\delta \omega_\phi^\da
\right)
\\
&+
\nu_1 \left( v_\ua\omega_\phi^\ua\delta a_\phi^\da
+ v_\da a_\phi^\da\delta \omega_\phi^\ua\right)
+
\nu_2 \left( v_\da \omega_\phi^\da\delta a_\phi^\ua
+ v_\ua a_\phi^\ua\delta \omega_\phi^\da
\right)
\Bigg)
\eal
\eeq

Provided the off-diagonal interlayer couplings are nonzero and the boundary fields vary independently, integrability of the boundary variation requires the two velocities to coincide,
\beq
v_\ua = v_\da =v.
\eeq
Under this condition, the required boundary term is
\beq\label{Bterm}
\bal
B&= -\frac{kv}{4\pi} \int dt d\phi  \left\langle \mA_\phi^{\ua 2} +\mA_\phi^{\da 2}
\right\rangle\bigg|_{M,N,K=0} 
\\&
-\frac{kv}{4\pi}\int dt d\phi\left(
\mu_{3\ua} a_\phi^{\ua 2}
+
\mu_{3\da} a_\phi^{\da 2}
+
2\nu_3 a_\phi^\ua a_\phi^\da
\right)
\\
&-\frac{kv}{4\pi}\int dt d\phi\left(
\mu_{0\ua} \omega_\phi^{\ua 2}
+
\mu_{0\da} \omega_\phi^{\da 2}
+
2\nu_0 \omega_\phi^\ua \omega_\phi^\da
\right)
\\
&-\frac{kv}{2\pi}\int dt d\phi\left(
\mu_{2\ua} \omega_\phi^\ua a_\phi^\ua
+
\mu_{2\da} \omega_\phi^\da a_\phi^\da
+
\nu_1 \omega_\phi^\ua a_\phi^\da
+
\nu_2 \omega_\phi^\da a_\phi^\ua
\right).
\eal
\eeq
Equivalently, the boundary term can be expressed compactly as
\beq\label{Bterm-final}
\bal
B&= -\frac{k}{4\pi}v \int dt d\phi \langle \mA_\phi^{\ua 2} +\mA_\phi^{\da 2}
\rangle\bigg|_{M,N,K=0} \\
&~ ~~~ -\frac{k}{4\pi}v \int dt d\phi \sum_{\si,\sj=\sua,\sda} \left(K_{\si\sj} a_\phi^{\i} a_\phi^{\j}
+ M_{\si\sj} \omega_\phi^{\i} \omega_\phi^{\j}
+ 2 N_{\si\sj}
\omega_\phi^\i a_\phi^\j \right).
\eal
\eeq
With this choice, the action is a true extremum when the field equations for $\mA_i$ hold, i.e., 
\beq
\delta S=-\frac{k}{2\pi}\int d^3x \;\epsilon^{ij}\left\langle \left(D_j \mA_t -\dot \mA_j \right)\delta \mA_i\right\rangle
\underset{{\rm on-shell}}{=}0.
\eeq

Since $\mF = \mF^\ua + \mF^\da$, it is useful to organize the action into intralayer and interlayer pieces
\beq
S=S_\ua + S_\da +S_\uda.
\eeq
The first two terms describe the individual layers, whereas the third collects their mutual couplings
\beq
\bal
S_\i&=\frac{k}{4\pi}\int d^3x \;\epsilon^{ij}\left\langle \mA_t^\i \mF_{ij}^\i- \mA_i^\i \dot \mA_j^\i\right\rangle
- \frac{k}{4\pi} v \int dt d\phi  \left\langle \mA_\phi^{\i 2} \right\rangle,
\\
S_\uda&= \frac{k}{4\pi} \int d^3x \;\epsilon^{ij}
\left\langle 
\mA_t^\ua \mF_{ij}^\da
+
\mA_t^\da \mF_{ij}^\ua
- \mA_i^\ua \dot \mA_j^\da
- \mA_i^\da \dot \mA_j^\ua
\right\rangle \\
&~~-\frac{k}{2\pi} v\,\int dt d\phi\,
 \left(\nu_0 \omega_\phi^\ua \omega_\phi^\da + \nu_1 \omega_\phi^\ua a_\phi^\da + \nu_2 a_\phi^\ua \omega_\phi^\da + \nu_3 a_\phi^\ua a_\phi^\da\right).
\eal
\eeq

Writing $\mA^\i = \textbf{A}^{\i A}g^{\i}_A$, where $g^{\i}_A = \{J^\i, P_a^\i,T^\i,Z^\i\}$ is a basis of layer-$\si$ algebra, variation of the action w.r.t $\textbf{A}^{\i A}_t$ leads to the constraints
\beq
\bal
\langle g^\ua_A g^\ua_B \rangle \textbf{F}_{ij}^{\ua B}   + \langle g^\ua_A g^\da_B \rangle \textbf{F}_{ij}^{\da B}   &= 0,\\
\langle g^\da_A g^\da_B \rangle \textbf{F}_{ij}^{\da B}   + \langle g^\da_A g^\ua_B \rangle \textbf{F}_{ij}^{\ua B}   &= 0.
\eal
\eeq
These constraints form a linear system that, using \eqref{InvTdoubleNW1} and \eqref{InvTdoubleNW2}, can be expressed in matrix notation as 
\beq
\Omega_{IJ} \mathcal{F}^I_{ij} = 0,\qquad \mathcal{F}^I_{ij}=\begin{pmatrix}
  \textbf{F}_{ij}^{\ua B} \\ \textbf{F}_{ij}^{\da B}  
\end{pmatrix}.
\eeq
Here $\Omega$ is the $10\times10$ matrix of the invariant bilinear form, with $I,J$ ranging over all generators. If $\Omega$ is non-degenerate, the constraints imply that each layer connection is flat. Thus, for $Det{(\Omega)} \neq 0$, the field equations reduce to
\beq
\textbf{F}_{ij}^{\ua B} =0, \qquad \textrm{and}\qquad \textbf{F}_{ij}^{\da B} =0,
\eeq
which can be written more conveniently for us as
\beq\label{eq:eom_bilayer_cs}
\mF_{ij}^\ua =0, \qquad \textrm{and}\qquad \mF_{ij}^\da =0.
\eeq
Using \eqref{InvTdoubleNW1} and \eqref{InvTdoubleNW2}, one finds the determinant $Det{(\Omega)}$,
\begin{align}
Det{(\Omega)} &= Det{(\Omega^\ua)} Det{(\Omega^\da)} - (\mu_1^{\ua} \mu_1^{\da})^4 (\nu_0 \beta_\ua\beta_\da +\nu_1 \beta_\ua + \nu_2 \beta_\da + \nu_3)^2,
\end{align}
where $\Omega^\ua$ and $\Omega^\da$ are the corresponding bilinear form metrics on each copy of the extended Nappi-Witten algebra
\begin{align}
    Det{(\Omega^\i)} = -(\mu_1^{\i})^4 (\beta_{\i}^2 \mu_0^{\i} + 2 \beta_{\i}\mu_2^{\i} +\mu_3^{\i}).
\end{align}

Locally, each flat connection is pure gauge and can therefore be written as
\beq\label{eq:gen_sol}
\mA_i^\i=   {G_\i}^{-1} \partial_i G_\i,
\eeq
with $G_\i$ an element belonging to the gauge group. It is worth noting that \eqref{eq:gen_sol} represents the most general solution in the presence of smooth bulk topology and can be extended by another term that accounts for the contribution of holonomy in the case of non-trivial bulk topology \cite{Elitzur:1989nr,Henneaux:2019sjx}.

Substituting the flat connections into the action yields
\beq
\bal
S=&-\frac{k}{4\pi}\int d^3x \;\epsilon^{ij}\left\langle \sum_{\si = \sua,\sda}\mA_i^\i \dot \mA_j^\i + \mA_i^\ua \dot \mA_j^\da
+ \mA_i^\da \dot \mA_j^\ua \right\rangle \\
&-\frac{k}{4\pi} v \int dt d\phi  \sum_{\si = \sua,\sda} \left\langle  \mA_\phi^{\i 2} \right\rangle\\
&-\frac{k}{2\pi}v\,\int dt d\phi\,
 \left(\nu_0 \omega_\phi^\ua \omega_\phi^\da + \nu_1 \omega_\phi^\ua a_\phi^\da + \nu_2 a_\phi^\ua \omega_\phi^\da + \nu_3 a_\phi^\ua a_\phi^\da\right).
\eal
\eeq
The interlayer contributions to the kinetic term remain non-vanishing only along the maximal abelian subalgebra spanned by $\{J^\i, T^\i, Z^\i\}$. To make this structure explicit, we employ a Gauss-like parametrization of the group elements in the Cartan-Weyl (ladder) basis,
\begin{align}\label{eq:Gauss_decomp} 
G_\i = e^{\sigma^\i E^{+\i}} e^{\theta^\i J^\i + \vartheta^\i T^\i + \varphi^\i Z^\i} e^{\tilde{\sigma}^\i E^{-\i}}, 
\end{align}
where 
\begin{align} 
E^{\pm\i} &= P_1^\i \mp i P_2^\i 
\end{align}
are the raising and lowering (ladder) generators that diagonalize the adjoint action of $J^\i$ and $Z^\i$ (with $[J^\i, E^{\pm\i}] = \pm i E^{\pm\i}$ and $[Z^\i, E^{\pm\i}] = \mp i \beta_\i E^{\pm\i}$). Here, $\theta^\i$, $\vartheta^\i$, $\varphi^\i$ are real fields, while $\sigma^\i$, $\tilde{\sigma}^\i$ are complex conjugate fields. Using \eqref{eq:gen_sol} with $G_\i$ given by the parametrization \eqref{eq:Gauss_decomp}, the action will be written as
\begin{align}\label{eq:Full_action_before_reduction}
    I =\frac{k}{4\pi} \int dt d\phi\, &\Bigg[ \sum_{\si = \sua,\sda}\bigg[\mu_1^\i e^{\pm i(\theta^\i - \beta_\i \varphi^\i)}\partial_\phi \sigma^\i \partial_- 
    \tilde{\sigma}^\i -2 \mu_1^\i \partial_\phi \vartheta^\i \partial_-(\theta^\i - \beta_\i \varphi^\i) \nonumber\\
    &+ \mu_0^\i \partial_\phi \theta^\i \partial_- 
    \theta^\i + \mu_3^\i \partial_\phi \varphi^\i \partial_-\varphi^\i + 2\mu_2^\i \partial_\phi \theta^\i \partial_-\varphi^\i\bigg] \nonumber\\
    &+2 \nu_0 \partial_\phi \theta^\ua \partial_- 
    \theta^\da + 2\nu_1 \partial_\phi \theta^\ua \partial_-\varphi^\da +2 \nu_2 \partial_\phi \varphi^\ua \partial_- 
    \theta^\da + 2\nu_3 \partial_\phi \varphi^\ua \partial_-\varphi^\da
    \Bigg].
\end{align}
Here $\partial_-=\partial_t-v\partial_\phi$, and the upper and lower signs in the exponential correspond to the $\sua$ and $\sda$ layers, respectively. Equivalently, the action can be expressed as
\beq
\bal
S=&\frac{k}{4\pi} \sum_{\si=\sua,\sda} \left[ \int dt d\phi\; \left\langle G^{-1}_{\i} (\partial_t - v \partial_\phi) G_{\i}  G^{-1}_\i \partial_\phi G_\i \right\rangle +  \frac{1}{3} \int_M\left\langle\left(G_\i^{-1} d G_\i \right)^3\right\rangle \right] \nonumber\\
&+\frac{k}{4\pi}\int dt d\phi \left[2 \nu_0 \partial_\phi \theta^\ua \partial_- 
    \theta^\da + 2\nu_1 \partial_\phi \theta^\ua \partial_-\varphi^\da +2 \nu_2 \partial_\phi \varphi^\ua \partial_- 
    \theta^\da + 2\nu_3 \partial_\phi \varphi^\ua \partial_-\varphi^\da\right] .
\eal
\eeq
When the off-diagonal entries of $M$, $N$, and $K$ vanish, the first line reduces to two decoupled chiral Wess-Zumino-Witten actions associated with the extended Nappi-Witten group. The second line encodes the interlayer couplings arising from the off-diagonal pairings in the invariant bilinear form. These topological bulk couplings induce interactions between the boundary fields.

To obtain the reduced boundary theory, we can eliminate $\tilde{\sigma}^\i$ fields through the equations of motion for conjugate fields $\sigma^\i$
\begin{align}
    \partial_\phi (e^{\pm i(\theta^\i - \beta_\i \varphi^\i)}\partial_- 
    \tilde{\sigma}^\i) = 0.
\end{align}
Variation with respect to $\vartheta^\i$ gives the additional constraints
\begin{align}
    \partial_\phi\partial_-(\theta^\i - \beta_\i \varphi^\i)=0.
\end{align}
These equations constrain the combinations $\theta^\i-\beta_\i \varphi^\i$ to be chiral, up to spatially constant modes. They admit solutions of the form
\begin{align}
    \theta^\i - \beta_\i \varphi^\i = \alpha^\i(t) + b^\i(x^+).
\end{align}
Inserting these solutions into \eqref{eq:Full_action_before_reduction} gives the boundary action
\begin{align}\label{eq:bdy_action_copropagate}
    S = \frac{k}{4\pi} \int dt d\phi\, &\Bigg[ \sum_{\si =\sua,\sda} \bigg[\left(\beta_\i^2\mu_0^\i+2\beta_\i\mu_2^\i+\mu_3^\i\right) \partial_\phi \varphi^\i \partial_- 
    \varphi^\i \bigg]\nonumber\\
    &+ \left(\nu_0 \beta_\ua\beta_\da +\nu_1 \beta_\ua + \nu_2 \beta_\da + \nu_3\right)\left(\partial_\phi \varphi^\ua \partial_-\varphi^\da + \partial_\phi \varphi^\da \partial_-\varphi^\ua\right)
    \Bigg].
\end{align}
Thus, diagonal boundary conditions on co-oriented layers produce two edge fields with the same propagation direction, together with a bilinear interlayer coupling. The resulting spectrum is not a counterpropagating pair of modes of the type naturally associated with a time-reversal-invariant bilayer.

Edge theories with these properties  have been considered in the context of bilayer Laughlin and Halperin states, within the general $K$-matrix formulation of fractional quantum Hall systems  \cite{Wen:1992uk,Wen:1992vi,Wen:1995qn}. In particular, the bilayer edge theories considered in 
\cite{NaudPryadkoSondhi2000,NaudPryadkoSondhi2001} (see also \cite{NomuraYoshioka1999,Orgad2007,ZhuLiuHaldaneSheng2016}) are closely related to the boundary action \eqref{eq:bdy_action_copropagate}. In the notation of \cite{NaudPryadkoSondhi2000}, the quadratic Hamiltonian is written in terms of two chiral bosons $u_i$, whose equal-time commutation relations are determined by  the Halperin matrix
\begin{equation}
K_{\rm H} =
\begin{pmatrix}
m & n \\
n & m'
\end{pmatrix}.
\end{equation}
We denote their interaction matrix by $W$, such that the 
quadratic Hamiltonian takes the form
\begin{equation}
H_0 = \frac{1}{4\pi}\int d\phi\,
W_{ij}\partial_\phi u_i\partial_\phi u_j .
\end{equation}
For a positive-definite Hamiltonian, the two modes have the same chirality when both eigenvalues of $K_{\rm H}$ have the same sign. In the positive-definite case considered in \cite{NaudPryadkoSondhi2000}, this requires $n^2<mm'$, with $m,m'>0$. The commutation relations of the fields $u_i$ imply that the kinetic matrix in the corresponding action is $K_{\rm H}^{-1}$. Introducing the fields
$\Phi=(\phi^{\ua},\phi^{\da})^T$
through $u=K_{\rm H}\Phi$, the quadratic action becomes
\begin{equation}
S=\frac{1}{4\pi}\int dt\,d\phi\,
\left(\partial_\phi\Phi^T K_{\rm H}\partial_t\Phi-\partial_\phi\Phi^T K_{\rm H}WK_{\rm H}\partial_\phi\Phi\right).
\end{equation}
Denoting the matrix of coefficients in \eqref{eq:bdy_action_copropagate} by
$K_{\rm eff}$ (see \eqref{actionKeff} in Section~\ref{sec:deformed_general_velocities}), the comparison with our boundary action
gives the identifications
\begin{equation}
kK_{\rm eff}=K_{\rm H}, \qquad
W=vK_{\rm H}^{-1}.
\end{equation}
In terms of the parameters of the invariant bilinear form, the first identification amounts to
\begin{align}
k\left(\beta_{\ua}^2\mu_0^{\ua}+2\beta_{\ua}\mu_2^{\ua}+\mu_3^{\ua}\right)&=m,\\
k\left(
\beta_{\da}^2\mu_0^{\da}+2\beta_{\da}\mu_2^{\da}+\mu_3^{\da}
\right)&=m',\\
k\left(\nu_0\beta_{\ua}\beta_{\da}+\nu_1\beta_{\ua}+\nu_2\beta_{\da}+\nu_3\right)&=n.
\end{align}
In the absence of mixed bulk pairings, i.e., $\nu_0=\nu_1=\nu_2=\nu_3=0$, the boundary action reduces to two independent chiral bosons with the same chirality, as in the $(m,m',0)$ Halperin states. Nonvanishing mixed pairings can couple the two bosons without changing their propagation directions, since the kinetic and Hamiltonian matrices are proportional. The action can still be brought to diagonal form by a field redefinition that mixes the original layer fields, see Appendix~\ref{app:general_chiral_diagonalization}.

The fact that in our case $W$ is not independent of $K_{\rm H}$ follows from the fact that both bosons in \eqref{eq:bdy_action_copropagate} propagate with the same velocity $v$. 

For symmetric layers $m=m'$, the normalized charged and neutral modes can be introduced as
\begin{align}
\phi_c &=
\sqrt{\frac{m+n}{2}}\left(\phi^{\ua}+\phi^{\da}\right),\\
\phi_n &=\sqrt{\frac{m-n}{2}}\left(\phi^{\da}-\phi^{\ua}\right).
\end{align}
Writing $W_{11}=W_{22}=v_0$ and $W_{12}=W_{21}=g$,
the corresponding velocities in the general bilayer edge theory are $v_c=(m+n)(v_0+g)$ and $v_n=(m-n)(v_0-g)$. Our boundary conditions select the case $v_c=v_n=v$, which requires $g=-nv_0/m$. For instance, for the $(331)$ Halperin state, this corresponds to $g=-v_0/3$. The same identification applies to the quadratic Hamiltonian and commutation relations of the $(331)$ edge theory discussed in \cite{ZhuLiuHaldaneSheng2016}. 

However, the interlayer electron tunneling considered in \cite{NaudPryadkoSondhi2000,NaudPryadkoSondhi2001,
NomuraYoshioka1999,Orgad2007,ZhuLiuHaldaneSheng2016} is not captured by the boundary action \eqref{eq:bdy_action_copropagate}. In particular, the tunneling potential term proportional to
$\cos(\sqrt{2(m-n)}\,\phi_n)$, which gives rise to the chiral sine-Gordon theory in the neutral sector, is absent from our construction. Note that quadratic edge theory for the $(331)$ Halperin state in the absence of interlayer tunneling was also considered in \cite{LiuLiFeldman2026}, where the kinetic matrix $K$ and the interaction matrix $U$ are independent. In their notation, the boundary action \eqref{eq:bdy_action_copropagate}
corresponds to $K=kK_{\rm eff}$ and $U=vK$.

\subsection{Deformed boundary theory: mixed conditions with independent layer velocities}
\label{sec:deformed_general_velocities}

In this section, we follow the standard theory of section \ref{sec:standard}, however we impose a non-diagonal boundary condition. 

We start by rephrasing the non-degenerate bilinear form $\Omega$ in more convenient form for what follows. Let $\Omega^\i$ be the single-layer invariant bilinear form defined
in Section \ref{sec:CS}, in the ordered basis
$g_A^\i=\{J^\i,P_1^\i,P_2^\i,T^\i,Z^\i\}$.
Its numerical matrix is
\beq\label{eq:new_layer_metric}
\Omega^\i=
\begin{pmatrix}
\mu_{0\i}&0&0&-\mu_{1\i}&\mu_{2\i}\\
0&\mu_{1\i}&0&0&0\\
0&0&\mu_{1\i}&0&0\\
-\mu_{1\i}&0&0&0&\beta_\i\mu_{1\i}\\
\mu_{2\i}&0&0&\beta_\i\mu_{1\i}&\mu_{3\i}
\end{pmatrix}.
\eeq
The mixed pairings are,
\beq\label{eq:new_mixed_form}
\bal
\langle J^\ua,J^\da\rangle&=\nu_0,
&\langle J^\ua,Z^\da\rangle&=\nu_1,\\
\langle Z^\ua,J^\da\rangle&=\nu_2,
&\langle Z^\ua,Z^\da\rangle&=\nu_3,
\eal
\eeq
with the reversed-order pairings fixed by symmetry. The bilinear form matrix $\Omega$ is
\beq\label{eq:new_bilinear}
\Omega=
\begin{pmatrix}\Omega^\ua&\Lambda\\
\Lambda^T&\Omega^\da\end{pmatrix},\qquad
\Lambda=
\begin{pmatrix}
\nu_0&0&0&0&\nu_1\\
0&0&0&0&0\\
0&0&0&0&0\\
0&0&0&0&0\\
\nu_2&0&0&0&\nu_3
\end{pmatrix}.
\eeq
The boundary variation \eqref{varBterm} can now be put in the form of
\beq\label{eq:new_variation}
\delta B =-\frac{k}{2\pi}\int dt\,d\phi\,\mathcal{A}_t^T\Omega\delta\mathcal{A}_\phi,
\eeq
where we used $\mA_\mu=\mathcal{A}_\mu^I g_I$ with $g^I$ generators of the double algebra. Rather than diagonal boundary conditions \eqref{bcond}, we impose mixed boundary conditions for the layers
\beq\label{eq:new_boundary_condition}
\mathcal{A}_t=\mathcal{V}\mathcal{A}_\phi,
\eeq
where $\mathcal{V}$ is the velocity matrix 
\begin{align}
\mathcal V=V\otimes I_5,
\qquad
V=\begin{pmatrix}
 v_\ua&\tilde{v}_\ua\\
 \tilde{v}_\da&v_\da
\end{pmatrix}.
\end{align}
Recalling that $\mathcal{A}_\mu = \begin{pmatrix} \textbf{A}^{\ua}_\mu \\ \textbf{A}^{\da}_\mu \end{pmatrix}$, the mixed boundary conditions are explicitly stated as
\begin{equation}\label{eq:mixed_bcond}
\begin{aligned}
\left(\textbf{A}_t^\ua - v_\ua \textbf{A}_\phi^\ua
-\tilde{v}_\ua \textbf{A}_\phi^\da\right)\bigg|_{\partial M}&=0\,\\
\left(\textbf{A}_t^\da - v_\da \textbf{A}_\phi^\da- \tilde{v}_\da \textbf{A}_\phi^\ua\right)\bigg|_{\partial M}&=0.\\
\end{aligned}    
\end{equation}
Substituting the boundary conditions \eqref{eq:new_boundary_condition} in
\eqref{eq:new_variation} gives
\beq\label{eq:new_velocity_variation}
\delta B
=-\frac{k}{2\pi}\int dt\,d\phi\,
\delta\mathcal A_\phi^T\Omega\mathcal V
\mathcal A_\phi.
\eeq
This variation is integrable for independent boundary
variations if and only if
\beq\label{eq:new_integrability}
\Omega\mathcal{V}
=\mathcal{V}^T\Omega.
\eeq
Provided \eqref{eq:new_integrability} holds, the required boundary functional is 
\beq\label{eq:new_boundary_functional}
B=-\frac{k}{4\pi}\int dt\,d\phi\,
\mathcal{A}_\phi^T\Omega\mathcal{V}
\mathcal{A}_\phi.
\eeq
The integrability condition \eqref{eq:new_integrability}, imposes a set of constraints on the parameters of the bilinear form and the velocities
\beq\label{eq:Integrability_conds_expanded}
\begin{aligned}
\tilde v_\da(\Lambda-\Lambda^T)&=0,\\
\tilde v_\ua(\Lambda-\Lambda^T)&=0,\\
\tilde v_\ua\Omega^\ua
-\tilde v_\da\Omega^\da
&=(v_\ua-v_\da)\Lambda.
\end{aligned}
\eeq
In the case where $\tilde{v}_\ua,\tilde{v}_\da \neq 0$, the first two constraints lead to $\Lambda = \Lambda^T$, which imposes $\nu_1 =\nu_2$ and therefore the last constraint in \eqref{eq:Integrability_conds_expanded} reads
\begin{align}
\tilde{v}_\ua \mu_{1\ua} &= \tilde{v}_\da \mu_{1\da},\label{eq:const1_components}\\
\beta_{\ua}&=\beta_{\da} =\beta,\label{eq:const2_beta}\\
\tilde{v}_\ua \mu_{k\ua} - \tilde{v}_\da \mu_{k\da} &= (v_\ua -v_\da) \nu_k. \quad k=0,2,3\label{eq:const3_components}
\end{align}

Imposing the conditions \eqref{eq:Integrability_conds_expanded}, we find that the right boundary term in the action is
\beq\label{Bterm-final_deformed}
\bal
B= -\frac{k}{4\pi}\int \!\!dt d\phi \sum_{\si,\sj=\sua,\sda} &\Bigg[ \tilde{\Omega}^\i V_{\si\sj}  \textbf{A}_\phi^{\i} \textbf{A}_\phi^{\j}+ {(KV)}_{\si\sj} a_\phi^{\i} a_\phi^{\j}
+ {(MV)}_{\si\sj} \omega_\phi^{\i} \omega_\phi^{\j}
+ 2 {(NV)}_{\si\sj}
\omega_\phi^\i a_\phi^\j \Bigg],
\eal
\eeq
where $\tilde{\Omega} = \Omega|_{M,N,K=0}$.

Similarly to the previous section, the variation with respect to the temporal gauge components of boundary action gives
\beq\label{eq:new_flatness}
\Omega_{IJ}\mathcal F_{ij}^{J}=0.
\eeq
Nondegeneracy of the bilinear form implies $\mF_{ij}^\ua=\mF_{ij}^\da=0$, so locally
\beq\label{eq:new_pure_gauge}
\mA_i^\i=G_\i^{-1}\partial_iG_\i.
\eeq
As in section \ref{sec:standard}, we consider the Gauss-like decomposition \eqref{eq:Gauss_decomp}. 
To streamline the calculation, we collect the scalar fields into a four-component vector $\chi$ and the doublets $\eta$, $\Phi$, and $X$
\begin{align}
\chi=
\begin{pmatrix}
\theta^{\ua}\\
\varphi^{\ua}\\
\theta^{\da}\\
\varphi^{\da}
\end{pmatrix},\quad
\eta=
\begin{pmatrix}
\vartheta^{\ua}\\
\vartheta^{\da}
\end{pmatrix},\quad
\Phi=
\begin{pmatrix}
\varphi^{\ua}\\
\varphi^{\da}
\end{pmatrix},\quad
X=
\begin{pmatrix}
X^{\ua}\\
X^{\da}
\end{pmatrix},
\end{align}
where $X^{\i} = \theta^{\i} -\beta \varphi^{\i}$.
We further introduce the matrices $\mathcal{G}$ and $\tilde{\mathcal{V}}$ which are built from matrices $M,N,K$, and velocity matrix
\begin{align}
    \mathcal{G} = 
    \begin{pmatrix}
    M & N\\ N^T & K    
    \end{pmatrix},\quad
    \tilde{\mathcal{V}} = V\otimes I_2,
\end{align}
and the diagonal matrix  $\mathcal{M}_\vartheta$
\begin{align}
    \mathcal{M}_\vartheta = 
    \begin{pmatrix}
    \mu_{1\ua} & 0\\ 0 & \mu_{1\da}    
    \end{pmatrix}.
\end{align}
In terms of these variables, the boundary action can be organized as
\begin{equation}
\begin{aligned}
S&=\frac{k}{4\pi}\int dt\,d\phi \Bigg(
\partial_t\chi^T\mathcal{H}\partial_\phi\chi
-\partial_\phi\chi^T\mathcal{H}\tilde{\mathcal{V}}\partial_\phi\chi
\\
&-\partial_t\eta^T\mathcal{M}_\vartheta \partial_\phi X
+\partial_\phi\eta^T \mathcal{M}_\vartheta(-\partial_t X+2V\partial_\phi X)\\
&-\lambda
\left(
\tilde{\sigma}^{\da}\partial_\phi X^{\da}
+i\partial_\phi\tilde{\sigma}^{\da}
\right)
\left(
\tilde{\sigma}^{\ua}\partial_\phi X^{\ua}
-i\partial_\phi\tilde{\sigma}^{\ua}
\right)
\\
&+\mu_{1\da}e^{-iX^{\da}}
\partial_\phi\sigma^{\da}
\left[
(\partial_t-v_{\da}\partial_\phi)
\tilde{\sigma}^{\da}
-i\tilde v_{\da}\tilde{\sigma}^{\da}
\partial_\phi X^{\ua}
\right]
\\
&+\mu_{1\ua}e^{iX^{\ua}}
\partial_\phi\sigma^{\ua}
\left[
(\partial_t-v_{\ua}\partial_\phi)
\tilde{\sigma}^{\ua}
+i\tilde v_{\ua}\tilde{\sigma}^{\ua}
\partial_\phi X^{\da}
\right]
\\
&-\lambda e^{i(X^{\ua}-X^{\da})}
\partial_\phi\sigma^{\da}
\partial_\phi\sigma^{\ua}\Bigg).
\end{aligned}
\end{equation}
Here $\lambda = \tilde{v}_{\ua} \mu_{1\ua} = \tilde{v}_{\da} \mu_{1\da}$ and $\mathcal{H}=P\mathcal{G}P^T$. The permutation matrix $P$
interchanges the positions of $\varphi^\ua$ and $\theta^\da$ in the field vector and is explicitly
\begin{align}
P=
    \begin{pmatrix}
        1 & 0 & 0 & 0\\
        0 & 0 & 1 & 0\\
        0 & 1 & 0 & 0\\
        0 & 0 & 0 & 1
    \end{pmatrix}.
\end{align}
The terms involving $\sigma^\i$ and $\tilde\sigma^\i$ are homogeneous of degree two in these fields. Their on-shell contribution
can therefore be expressed as a total derivative, subject to the boundary conditions on the auxiliary fields. Variation with respect to
$\vartheta^\i$ yields the coupled constraints 
\begin{equation}\label{eq:const_reduction_vartheta}
    \partial_\phi (\partial_t X - V \partial_\phi X) = 0.
\end{equation}
Upon imposing these constraints, the dependence on $\vartheta^\i$ drops out, and the remaining action becomes
\begin{equation}
\begin{aligned}
S&=\frac{k}{4\pi}\int dt\,d\phi \left(
\partial_t\chi^T\mathcal{H}\partial_\phi\chi
-\partial_\phi\chi^T\mathcal{H}\tilde{\mathcal{V}}\partial_\phi\chi \right),
\end{aligned}
\end{equation}
on the constraint surface given by the constraints \eqref{eq:const_reduction_vartheta}. The equations of motion for $\theta^\i$ provide a further constraint,
\begin{equation}\label{eq:const_reduction_theta}
\partial_\phi\left(
2C\partial_t\Phi-(CV+V^T C)\partial_\phi \Phi
\right)=0,
\end{equation}
where $C = N + \beta M$. Using \eqref{eq:const_reduction_vartheta} and \eqref{eq:const_reduction_theta}, we find that the remaining $\theta^\i$
dependent contributions reduce to total derivatives. The effective boundary action is 
\begin{equation}\label{actionKeff}
\begin{aligned}
S&=\frac{k}{4\pi}\int dt\,d\phi \left(
\partial_t\Phi^T K_{\textrm{eff}}\partial_\phi\Phi
-\partial_\phi\Phi^T K_{\textrm{eff}}V\partial_\phi\Phi \right),
\end{aligned}
\end{equation}
where the effective coupling matrix is $K_{\textrm{eff}} = K+B_\beta N+N^TB_\beta+B_\beta MB_\beta$, with $B_\beta=\operatorname{diag}(\beta_\ua,\beta_\da)$, or explicitly
\begin{equation}
K_{\mathrm{eff}}=
\begin{pmatrix}
\mu_{3\ua}+2\beta_\ua \mu_{2\ua}+\beta_\ua^2\mu_{0\ua}
&
\nu_3+\beta_\ua \nu_1+ \beta_\da\nu_2+\beta_\ua\beta_\da\nu_0
\\
\nu_3+\beta_\ua \nu_1+ \beta_\da\nu_2+\beta_\ua\beta_\da\nu_0
&
\mu_{3\da}+2\beta_\da \mu_{2\da}+\beta_\da^2\mu_{0\da}
\end{pmatrix}.
\end{equation}
An analogous boundary action was obtained in
\cite{Santos_2011} from the Abelian Chern--Simons description of time-reversal-symmetric fractional incompressible liquids. Their gauge condition relating the temporal and spatial
components of the Abelian gauge fields has the same structure as mixed boundary conditions \eqref{eq:mixed_bcond}.

In the case of non-zero mixed velocities, $\tilde{v}_\ua,\tilde{v}_\da \neq 0$, \eqref{eq:const2_beta} is satisfied and $K_{\mathrm{eff}}$ becomes $K_{\mathrm{eff}}=K+\beta (N+ N^T) +\beta^2 M$. The matrix $K_{\mathrm{eff}}$ is the restriction of the invariant bilinear form onto the $Y^\i$ directions. These directions may be chosen to generate a compact Abelian subgroup. Thus, $K_{\mathrm{eff}}$
governs the compact edge sector and must be distinguished from the $Z$-sector matrix $K$ entering the flat spin connection response \eqref{eq:Kmatrix_action}. The global gauge-group completion, compactification lattice, and level-quantization conditions are explained in Appendix~\ref{app:interpret_global}.

In terms of the original fields $\varphi^\i$, the action reads
\begin{equation}\label{eq:final_boundary_action_general_case}
\begin{aligned}
S &=\frac{k}{4\pi}\int dt\,d\phi\,\Bigg(\sum_{\si,\sj=\sua,\sda}
\bigg[(K_{\textrm{eff}})_{\si\sj}\partial_t\varphi^\i \partial_\phi \varphi^\j -(K_{\textrm{eff}}V)_{\si\sj}\partial_\phi \varphi^\i \partial_\phi \varphi^\j \bigg]\Bigg).
\end{aligned}
\end{equation}
This is indeed an action composed of two chiral modes whose propagation directions depend on the velocity parameters. The Hamiltonian is positive definite precisely when $K_{\textrm{eff}}V$ is a positive-definite matrix. 

To identify the propagating normal modes, we diagonalize the velocity matrix. 
We define
\beq\label{eq:genvel_velocity_parameters}
\bar v=\frac{v_\ua+v_\da}{2},\qquad
\Delta=\frac{v_\ua-v_\da}{2},\qquad
q=\sqrt{\Delta^2+\tilde{v}_\ua\tilde{v}_\da}.
\eeq
The eigenvalues of $V$ are
\beq\label{eq:genvel_eigenvelocities}
u_\pm=\bar v\pm q.
\eeq
For nonzero mixed velocities, the velocity matrix has two distinct
real eigenvalues precisely when $q^2>0$.   
The two modes counterpropagate when
$u_+u_- =v_\ua v_\da-\tilde{v}_\ua\tilde{v}_\da<0$.
For non-zero mixed velocities, i.e., $\tilde v_\ua\tilde v_\da\neq0$, the diagonalization gives
\beq\label{eq:genvel_kappa_general}
\begin{aligned}
\kappa_\pm={}&
\operatorname{sgn}\!\left[\tilde v_\ua(q\mp\Delta)\right]
\bigg[
\frac{\tilde v_\ua(K_{\mathrm{eff}})_{\sua\sua}
      +\tilde v_\da(K_{\mathrm{eff}})_{\sda\sda}}
     {4\tilde v_\ua\tilde v_\da}
\pm \frac{q(K_{\mathrm{eff}})_{\sua\sda}}
            {2\tilde v_\ua\tilde v_\da}
\bigg],
\end{aligned}
\eeq
where the upper and lower sign inside the square brackets is chosen for
$\kappa_+$ and $\kappa_-$ respectively. This formula follows from
\eqref{eq:genvel_eff_compatibility} and has no implicit positivity
assumption on the mixed velocities.  In particular,
\beq\label{eq:genvel_det_identity}
\kappa_+\kappa_-=
\frac{\det K_{\mathrm{eff}}}
     {4|\tilde v_\ua\tilde v_\da|},
\eeq
as required for a real congruence transformation.

The diagonal boundary action is therefore
\begin{equation}\label{eq:final_bdy_action_deformed_first}
\begin{aligned}
S=\frac{k}{4\pi}\int dt\,d\phi\,\bigg[
&\kappa_+\,\partial_\phi\varphi_+
 \boldsymbol{\partial}_-\varphi_+ +\kappa_-\,\partial_\phi\varphi_-
 \boldsymbol{\partial}_+\varphi_-
\bigg],
\end{aligned}
\end{equation}
where the derivatives are defined by
\begin{align}
   \boldsymbol{\partial}_{\mp} = \partial_t - u_{\pm} \partial_\phi.
\end{align}

The normalization is a choice of field coordinates; different real
normalizations yield the same eigenvelocities but different numerical
kinetic coefficients. Their relation to the compactification lattice and
the special parameter branches will be discussed in Section \ref{sec:physical_interpretation}. The reduction to this diagonal form is a
local Gaussian change of variables, not necessarily an automorphism
of the compact edge-field lattice.  In particular, if the original
layer fields have compactification lattice $\Gamma_\Phi$, the
normal modes inherit $\Gamma_\Psi=E^{-1}\Gamma_\Phi$;
we must carry this lattice and the allowed vertex operators through
the transformation.  The underlying physical operator content is
unchanged, but its expression in the propagating modes can depend on
the interlayer interaction.  The general analysis, including either
signature of $K_{\mathrm{eff}}$ and exceptional degenerate velocity
matrices, is given in Appendix~\ref{app:general_chiral_diagonalization}. 

We now restrict the general integrable boundary theory to the nondegenerate ($\det\Omega\ne0$) and an \emph{interacting} edge, i.e., a nonzero mixed boundary
current-current coupling which then requires
\begin{enumerate}
\item an integrable boundary
variation,
\item a positive-definite Hamiltonian quadratic form on
nonzero spatial gradients,
\item a nonzero
coupling of \emph{each} layer to the candidate electromagnetic
background, and
\item agreement between the chiralities carried by the
compact edge kinetic matrix and the Abelian bulk Chern-Simons matrix.
\end{enumerate}
The requirement of having an interacting edge distinguishes the interacting family from its decoupled limit. 

These conditions can be satisfied for different choices of mixed velocities $\tilde v_\ua\tilde v_\da>0$,
$\tilde v_\ua\tilde v_\da<0$, and
$\tilde v_\ua=\tilde v_\da=0$. We provide complete discussion of each case in Appendix \ref{app:other_velocity_patterns}. All these cases can admit both co-propogating and counter-propagating normal modes subject to the integrability condition. 

The case of zero mixed velocity, $\tilde v_\ua=\tilde v_\da=0$, when $q=0$, i.e., $v_\ua = v_\da=v$, coincides with the model discussed in Section \ref{sec:standard}. Here, the normal modes become
\beq\label{eq:normal_modes_vanishing_mixed_velocity}
\begin{aligned}
\kappa_\pm
=\frac{
(K_{\mathrm{eff}})_{\sua\sua}
+(K_{\mathrm{eff}})_{\sda\sda}
}{2}
\pm
\frac12
\sqrt{
\left[
(K_{\mathrm{eff}})_{\sua\sua}
-(K_{\mathrm{eff}})_{\sda\sda}
\right]^2
+
4(K_{\mathrm{eff}})_{\sua\sda}^2
},
\end{aligned}
\eeq
and we have $u_+ =u_- = v$. This provides the co-propagating modes of the boundary action \eqref{eq:bdy_action_copropagate}. 

If we are further interested in solutions relevant to the fractional quantum spin Hall theories, besides the above criteria (i)-(iv), it requires
\begin{enumerate}
    \item[(v)] time-reversal symmetry realized by
exchange of the two complete Nappi-Witten copies.
\end{enumerate}

The only solution that respects all these conditions will have non-zero opposite mixed velocities, i.e., $\tilde v_\ua\tilde v_\da<0$. The other integrable velocity patterns, including the decoupled time-reversal compatible solution, are summarized in Appendix~\ref{app:general_chiral_diagonalization}.

In this domain, the two real normal mode expressions \eqref{eq:genvel_kappa_general} are valid only if
\beq\label{eq:genvel_class2_real_domain}
\Delta^2>-\tilde v_\ua\tilde v_\da,
\qquad 0<q<|\Delta|,
\eeq
and the kinetic coefficients of the normal modes are
\beq\label{eq:normal_modes_opp_vel}
\begin{aligned}
\kappa_\pm
=
\pm\frac{\operatorname{sgn}(\tilde v_\ua\Delta)}
{4|\tilde v_\ua\tilde v_\da|}
\Big[
\tilde v_\ua(K_{\mathrm{eff}})_{\sua\sua}
+\tilde v_\da(K_{\mathrm{eff}})_{\sda\sda}
\pm 2q(K_{\mathrm{eff}})_{\sua\sda}
\Big].
\end{aligned}
\eeq
There is a special point that is relevant to the opposite-sign limit of the bulk couplings. When $\tilde{v}_\ua=-\tilde{v}_\da = \tilde{v}$, \eqref{eq:const1_components} requires $\mu_{1\ua}=-\mu_{1\da}$. If $\Delta \neq 0 $, the constraint \eqref{eq:const3_components} is satisfied, when $\Lambda=0$ and
$\Omega^\ua=-\Omega^\da$. 

As shown in Section~\ref{sec:physical_interpretation}, direct
layer-exchange time reversal requires opposite single-layer bilinear forms and opposite diagonal and mixed velocities. In the interacting and propagating sector the allowed family of solutions are given by
\begin{align}\label{eq:selected_edge_conditions}
 \tilde v_\ua=&-\tilde v_\da=\tilde v\ne0,\qquad \Omega^\da=-\Omega^\ua,\qquad \Lambda=0,\nonumber\\
 v_\ua=&-v_\da=v,\qquad \beta_\ua=\beta_\da=\beta\ne0.
 \end{align}
The condition $v_\ua=-v_\da=v$ is imposed by time-reversal symmetry and the condition $\beta_\ua=\beta_\da=\beta\ne0$ is to guarantee nonzero coupling of both layers to the electromagnetic
background. 

For this family of solution we have
\beq\label{eq:selected_edge_matrices}
 \begin{aligned}
 K_{\mathrm{eff}}=&(K_{\mathrm{eff}})_{\sua\sua}\begin{pmatrix}1&0\\0&-1\end{pmatrix},
 ~~~\qquad K=\mu_{3\ua}\begin{pmatrix}1&0\\0&-1\end{pmatrix},\\
 V=&\begin{pmatrix}v&\tilde v\\-\tilde v&-v\end{pmatrix},\qquad\qquad
 K_{\mathrm{eff}}V=
 (K_{\mathrm{eff}})_{\sua\sua}\begin{pmatrix}v&\tilde v\\\tilde v&v\end{pmatrix}.
 \end{aligned}
\eeq
We can always choose the orientation such that $(K_{\mathrm{eff}})_{\sua\sua},\mu_{3\ua},v>0$. Positivity of Hamiltonian ($K_{\mathrm{eff}}V>0$) is immediate. We will have a nondegenerate bulk bilinear form when $\mu_{1\ua}\ne0$ and $(K_{\mathrm{eff}})_{\sua\sua}\ne0$. For $k>0$, nonzero interaction and criteria (i)-(v) are all satisfied since
\beq\label{eq:selected_edge_stability}
 (K_{\mathrm{eff}})_{\sua\sua}v>0,\qquad 0<|\tilde v|<|v|,\qquad (K_{\mathrm{eff}})_{\sua\sua}\mu_{3\ua}>0,
 \qquad \beta\mu_{1\ua}\ne0.
\eeq
The two modes then counterpropagate with
\beq\label{eq:genvel_opposite_sign_mixing}
 u_\pm=\pm\sqrt{v^2-\tilde v^2},\qquad
 0<|\tilde v|<v.
\eeq
At $|\tilde v|=v\ne0$ the velocity matrix develops a nontrivial Jordan block, while for $|\tilde v|>v$ the velocities
are nonreal.  These and the other general diagonalization cases
are analyzed in Appendix~\ref{app:general_chiral_diagonalization}.

\subsubsection*{Remark on marginal boundary deformations}

The mixed boundary conditions can be viewed as marginal deformations of
 the Gaussian edge Hamiltonian.  At fixed invariant bilinear form
 $\Omega$ and fixed $K_{\mathrm{eff}}$, an infinitesimal deformation
 $V\mapsto V+\delta V$ preserving
 $\Omega\mathcal V=\mathcal V^T\Omega$ produces
\beq\label{eq:genvel_marginal_deformation}
\delta S_{\partial}
=-\frac{k}{4\pi}\int dt\,d\phi\;
\partial_\phi\Phi^T K_{\mathrm{eff}}\,\delta V\,
\partial_\phi\Phi.
\eeq
This is quadratic in the Abelian edge currents
 $J^{\i}\propto\partial_\phi\varphi^{\i}$.
The product of two such currents has scaling dimension two; within the local derivative-only Gaussian theory, the corresponding current-current perturbations are exactly marginal \cite{Ebert:2024zwv}. They continuously modify the edge Hamiltonian and mode velocities without changing the first-order kinetic form or the bulk Chern-Simons bilinear couplings. Boundary integrability and positivity of the Hamiltonian remain separate requirements.

For the selected interacting edge in \eqref{eq:selected_edge_conditions},
 $K_{\mathrm{eff}}=(K_{\mathrm{eff}})_{\sua\sua}\operatorname{diag}(1,-1)$, and the spatial part of the
 Hamiltonian is
\beq\label{eq:genvel_marginal_hamiltonian}
H_{\partial}=\frac{k}{4\pi}(K_{\mathrm{eff}})_{\sua\sua}\int d\phi\;
\bigl[v \bigl((\partial_\phi\varphi^{\ua})^2
 +(\partial_\phi\varphi^{\da})^2\bigr)
 +2\tilde{v}\partial_\phi\varphi^{\ua}
                 \partial_\phi\varphi^{\da}\bigr].
\eeq
At $\tilde{v}=0$, the $\sua$ and $\sda$ currents are respectively right- and left-moving (taking $v>0$), so switching on $\tilde{v}$ is precisely an interlayer $J\bar J$ density-density interaction. For $v>|\tilde{v}|$ and $(K_{\mathrm{eff}})_{\sua\sua}>0$, introduce the continuous hyperbolic rotation
\beq\label{eq:genvel_marginal_boost}
\Phi=B(\xi)\widehat\Psi,\qquad
B(\xi)=
\begin{pmatrix}\cosh\xi&\sinh\xi\\
                \sinh\xi&\cosh\xi\end{pmatrix},\qquad
\tanh(2\xi)=-\frac{\tilde{v}}{v}.
\eeq
The transformation is the kinetic-form-preserving realization of
the eigenmode construction developed in
Appendix~\ref{app:general_chiral_diagonalization}; it does not
introduce an independent pair of propagating fields.  In the
orientation selected above, the diagonal edge action is 
\beq\label{eq:final_bdy_action_deformed}
\begin{aligned}
 S_\partial=\frac{k}{4\pi}(K_{\mathrm{eff}})_{\sua\sua}\int dt\,d\phi\,\Big[
 &\partial_\phi\widehat\varphi_+
 (\partial_t-q\partial_\phi)\widehat\varphi_+ -\partial_\phi\widehat\varphi_-
 (\partial_t+q\partial_\phi)\widehat\varphi_-\Big],
\end{aligned}
\eeq
where $q=\sqrt{v^2-\tilde v^2}$. The boost preserves the kinetic form,
$B(\xi)^T K_{\mathrm{eff}}B(\xi)=K_{\mathrm{eff}}$,
and diagonalizes the full Hamiltonian
\beq\label{eq:genvel_marginal_diagonal_hamiltonian}
H_{\partial}=\frac{kq}{4\pi}(K_{\mathrm{eff}})_{\sua\sua}
\int d\phi\;
\bigl[(\partial_\phi\widehat\varphi_+)^2
     +(\partial_\phi\widehat\varphi_-)^2\bigr].
\eeq
Thus the normal-mode action contains only chiral-current squares,
 not an explicit $J_+\bar J_-$ term.  This does \emph{not} mean that
 the $J\bar J$ perturbation has disappeared or turned by itself into
 purely chiral terms.  Indeed, the isolated interlayer operator obeys
\beq\label{eq:genvel_marginal_operator_under_boost}
\begin{aligned}
\partial_\phi\varphi^{\ua}\partial_\phi\varphi^{\da}
=\frac12\sinh(2\xi)
  \bigl[(\partial_\phi\widehat\varphi_+)^2
        +(\partial_\phi\widehat\varphi_-)^2\bigr]+\cosh(2\xi)\,
  \partial_\phi\widehat\varphi_+
  \partial_\phi\widehat\varphi_-.
\end{aligned}
\eeq
 Its mixed contribution cancels against the mixed terms generated by transforming the original diagonal Hamiltonian. A local interlayer density-density interaction is a meaningful boundary coupling, for example between nearby or screened counterpropagating edge channels; it does not require a nonzero bulk cross-copy pairing $\Lambda$.

The same quadratic edge theory appears in the description
of counter-propagating fractional Hall states in
mirror-symmetric Dirac semimetals \cite{Barlas2018}.
In this case, the two chiral bosons describe the edge modes
of the even and odd parity sectors, with opposite filling
fractions $\nu_\pm=\pm 1/m$.
Their interacting boundary action coincides with ours upon
the identification
\begin{equation}
k(K_{\mathrm{eff}})_{\sua\sua}
=\frac{1}{|\nu_\pm|}=m,\qquad\tilde v=v_d,
\end{equation}
where $v_d$ denotes their intermode interaction parameter.
The diagonalization of their boundary action also gives
two counter-propagating modes with velocities of magnitude
$\sqrt{v^2-v_d^2}$, in agreement with
\eqref{eq:genvel_opposite_sign_mixing}.
Notice, however, that in their system the two modes are
associated with opposite mirror parities rather than
with two layers related by time reversal.

A further qualification concerns the compactification lattice.  If
the original physical layer fields have primitive identifications
$\Phi\sim\Phi+2\pi n$, $n\in\mathbb Z^2$, then
$\widehat\Psi=B(-\xi)\Phi$ instead obeys
\beq\label{eq:genvel_marginal_boost_lattice}
 \widehat\Psi\sim\widehat\Psi+2\pi B(-\xi)n,
 \qquad n\in\mathbb Z^2.
\eeq
For $\tilde v_\ua\ne0$, the boost is not in
$GL(2,\mathbb Z)$ for this primitive lattice; it changes the
\emph{coordinate representation}, not the physical set of allowed
compact operators.  In particular,
$\varphi^\ua=\cosh\xi\,\widehat\varphi_+
+\sinh\xi\,\widehat\varphi_-$, so a single-layer vertex operator $e^{i\ell\varphi^\ua}$, when allowed
by the physical operator lattice, becomes
$e^{i\ell\cosh\xi\,\widehat\varphi_+
+i\ell\sinh\xi\,\widehat\varphi_-}$.
Consequently, a perturbation applied to one layer generically
excites both propagating modes and, through the mixed velocity,
can induce a dynamical response in the other layer.  The physical
lattice stays fixed, but its normal-mode representation and the
scaling dimensions of permitted operators depend on $\xi$.
Details, including the choice of global compactification, are in Appendix~\ref{app:general_chiral_diagonalization}.

\section{Time reversal and the interpretation of the interacting boundary modes}
\label{sec:physical_interpretation}

We now analyze the interacting, positive-energy solution
\eqref{eq:selected_edge_conditions}.  Time reversal is implemented
here by exchanging the two complete Nappi--Witten copies, not merely
by exchanging their Gaussian normal modes.  The global realization
on compact operators and the role of background sources require the
additional qualifications discussed in
Appendices~\ref{app:interpret_global} and
\ref{app:general_chiral_diagonalization}.

\subsection{Time reversal of the selected boundary action}
\label{sec:phys_general_normal_TR}
One expects that time-reversal invariance exchanges the left and right moving fields. Therefore, a natural field transformation under time-reversal operator is
\beq\label{eq:phys_general_normal_exchange}
 \mathcal T:\quad
 \varphi_+(t,\phi)\longmapsto\varphi_-(-t,\phi),\qquad
 \varphi_-(t,\phi)\longmapsto\varphi_+(-t,\phi).
\eeq
The quadratic action \eqref{eq:final_bdy_action_deformed_first} is invariant under the transformations \eqref{eq:phys_general_normal_exchange} when
\beq\label{eq:phys_general_normal_exchange_conditions}
\bar v=0,\qquad \kappa_+=-\kappa_-.
\eeq
The first condition, i.e. $v_{\ua}=-v_{\da}$, gives $u_\pm=\pm q$ and the second ensures that the two first-order kinetic terms are exchanged with the required relative sign. Thus the required equal-and-opposite diagonal velocities follow
from time-reversal symmetry. To see this explicitly, let $P_{\rm ex}=\bigl(\begin{smallmatrix}0&1\\1&0\end{smallmatrix}\bigr)$
exchange the physical layer fields and reverse time.  Invariance of
the reduced first-order action requires
\beq\label{eq:phys_general_layer_velocities}
 P_{\rm ex}^{-1}VP_{\rm ex}=-V,
\eeq
and
\beq\label{eq:phys_general_edge_antiisometry}
 P_{\rm ex}^TK_{\mathrm{eff}}P_{\rm ex}
 =-K_{\mathrm{eff}}.
\eeq
The boost $\Phi=B(\xi)\widehat\Psi$ commutes with the layer
exchange matrix. Therefore the induced action on the diagonal
normal-mode fields has the same exchange form,
\beq
 \mathcal T:\qquad
 \widehat\varphi_+(t,\phi)\longmapsto
 \widehat\varphi_-(-t,\phi),\qquad
 \widehat\varphi_-(t,\phi)\longmapsto
 \widehat\varphi_+(-t,\phi).
\eeq
In these boost-adapted coordinates the two first-order kinetic
coefficients are $\kappa_\pm=\pm (K_{\mathrm{eff}})_{\sua\sua}$, while their
velocities are $u_\pm=\pm q$.
This is a symmetry of the real Gaussian boundary action.
Its implementation on the primitive compact operator lattice
and the affine time-reversal shift must be specified separately
\cite{LevinStern2012}.

\subsection{The complete bulk condition and its consequences}
\label{sec:phys_general_bulk_TR}
Time reversal of the complete doubled Chern--Simons theory must
extend to a real Lie-algebra automorphism $\mathbb W$ satisfying
the anti-isometry condition
\beq\label{eq:phys_general_bulk_antiisometry}
 \mathbb W^T\Omega\mathbb W=-\Omega.
\eeq
For exchange of the two complete five-dimensional copies,
$\mathbb W=\bigl(\begin{smallmatrix}0&I_5\\ I_5&0\end{smallmatrix}\bigr)$,
this becomes
\beq\label{eq:phys_general_bulk_exchange}
 \Omega^\da=-\Omega^\ua,\qquad
 \Lambda^T=-\Lambda.
\eeq
It is realized in the original parametrization by
$\mu_{j\da}=-\mu_{j\ua}$ for $j=0,1,2,3$ and
$\beta_\da=\beta_\ua$, together with
$\nu_0=\nu_3=0$ and $\nu_2=-\nu_1$ before imposing
boundary integrability.  The equality of the $\beta$ parameters
is also needed for the exchange to preserve the algebraic structure. The bulk anti-isometry criterion is analogous to that appearing
in the Abelian Chern--Simons description of time-reversal-symmetric
fractional topological insulators
\cite{LevinStern2009,Santos_2011,LevinStern2012}.
Here, however, this condition is imposed on the full invariant
bilinear form of the doubly extended Nappi--Witten algebra.

It is essential to impose integrability and the bulk symmetry
condition \emph{simultaneously}.  Since both mixed velocities are
nonzero, \eqref{eq:Integrability_conds_expanded} requires
$\Lambda=\Lambda^T$.  Combining this with
\eqref{eq:phys_general_bulk_exchange} gives
\beq\label{eq:phys_general_lambda_zero}
 \Lambda=0.
\eeq
The same conclusion was obtained already in Section
\ref{sec:deformed_general_velocities}: after taking
$\Omega^\da=-\Omega^\ua$ and
$\tilde v_\da=-\tilde v_\ua\ne0$, the remaining
integrability relation is $(v_\ua-v_\da)\Lambda=0$, so a
nonzero-velocity solution forces $\Lambda=0$.
This shows that the absence of bulk cross-copy pairings does not
follow from suppressing the boundary interaction; the mixed
velocity $\tilde v\ne0$ is compatible with both integrability
and full direct-exchange time reversal.

The opposite-sign bulk form is nondegenerate precisely when
$\mu_{1\ua}\ne0$ and $(K_{\mathrm{eff}})_{\sua\sua}\ne0$.
The nondegenerate same-sign-mixed-velocity family does not admit a
bulk anti-isometry; the proof and the other integrable velocity
patterns are presented in
Appendix~\ref{app:general_chiral_diagonalization}.  This direct exchange is the symmetry realization adopted in this paper; more
general automorphisms would require a separate analysis.

\subsection{Response of the existing Abelian fields}\label{sec:phys_general_A_response}

We examine the Abelian effective sector of the original doubled Nappi-Witten Chern-Simons theory in the flat spin connection limit of
Section \ref{sec:CS}. In this effective description the existing fields
$A^{\i}$ are held fixed. We introduce their symmetric and antisymmetric combinations,
\beq\label{eq:phys_general_charge_spin_sources}
 A^q=\frac{A^{\ua}+A^{\da}}{2},\qquad
 A^s=\frac{A^{\ua}-A^{\da}}{2},
\eeq
where $A^q$ and $A^s$ can be interpreted as candidate electromagnetic and spin
backgrounds, respectively. Such an identification assumes the
corresponding conserved $U(1)$ currents and fixes the normalization of their charges.

Writing $\mathbf a=(a^{\ua},a^{\da})^T$, the resulting effective bulk
action \eqref{eq:Kmatrix_action} takes the form

\beq\label{eq:phys_general_A_bulk}
\begin{aligned}
 S_{\mathrm{flat}}=-\frac{1}{4\pi}\int_M\Big(
 &\mathbf a^T\mathsf K_Z\,d\mathbf a
 +2A^q\wedge(t_q)^T d\mathbf a
 +2A^s\wedge(t_s)^T d\mathbf a\Big),\qquad \mathsf K_Z=k K,
\end{aligned}
\eeq
where
\beq\label{eq:phys_general_A_charge_vector}
 K=\begin{pmatrix}\mu_{3\ua}&\nu_3\\
\nu_3&\mu_{3\da}\end{pmatrix},\qquad
t_q=k\begin{pmatrix}\beta_{\ua}\mu_{1\ua}\\ \beta_{\da}\mu_{1\da}\end{pmatrix},\qquad
t_s=k\begin{pmatrix}\beta_{\ua}\mu_{1\ua}\\-\beta_{\da}\mu_{1\da}\end{pmatrix}.
\eeq
The electromagnetic coupling of layer $\si$ is proportional to
$\beta_\i\mu_{1\i}$.  Since a nondegenerate bilinear form has
$\mu_{1\i}\ne0$, requiring \emph{both} layers to couple
nontrivially to $A^q$ means $\beta_\ua,\beta_\da\ne0$.  In the interacting family \eqref{eq:selected_edge_conditions}, integrability further requires $\beta_\ua=\beta_\da=\beta\ne0$.

Assuming $\det K\neq0$, variation with respect to the dynamical
fields $\mathbf a$ gives
\beq
 \mathsf K_Z\,d\mathbf a+t_q\,dA^q+t_s\,dA^s=0,
\eeq
with local solution, modulo flat contributions and gauge
transformations,
\beq
 \mathbf a=-\mathsf K_Z^{-1}(t_q A^q+t_s A^s).
\eeq
Substituting this solution into the bulk action gives the local background response, up to boundary and global contributions,
\beq\label{eq:phys_general_effective_A_action}
\begin{aligned}
 S_{\mathrm{eff}}[A^q,A^s]
 =\frac{1}{4\pi}\int_M\big(&
 \nu_{qq}A^q\wedge dA^q
 +2\nu_{qs}A^q\wedge dA^s
 +\nu_{ss}A^s\wedge dA^s\big),
\end{aligned}
\eeq
where 
\beq
\nu_{qq}=t_q^T\mathsf K_Z^{-1}t_q,\qquad
 \nu_{ss}=t_s^T\mathsf K_Z^{-1}t_s,\qquad
 \nu_{qs}=t_q^T\mathsf K_Z^{-1}t_s.
\eeq
Explicitly,
\beq\label{eq:phys_general_effective_response_general}
\begin{aligned}
\nu_{qq} &=\frac{k}{\det K}
 \big(\beta_{\ua}^2\mu_{1\ua}^2\mu_{3\da}
 +\beta_{\da}^2\mu_{1\da}^2\mu_{3\ua}
 -2\beta_{\ua}\beta_{\da}\mu_{1\ua}\mu_{1\da}\nu_3\big),\\
\nu_{ss} &=\frac{k}{\det K}
 \big(\beta_{\ua}^2\mu_{1\ua}^2\mu_{3\da}
 +\beta_{\da}^2\mu_{1\da}^2\mu_{3\ua}
 +2\beta_{\ua}\beta_{\da}\mu_{1\ua}\mu_{1\da}\nu_3\big),\\
\nu_{qs} &=\frac{k}{\det K}
 \big(\beta_{\ua}^2\mu_{1\ua}^2\mu_{3\da}
 -\beta_{\da}^2\mu_{1\da}^2\mu_{3\ua}\big).
\end{aligned}
\eeq
These coefficients characterize the charge-charge, spin-spin,
and mixed charge-spin responses. Under time-reversal combined with exchange of the two layers, $A^q$ is even and $A^s$ is odd under the internal action. Together with
the reversal of spacetime orientation, the pure charge and pure spin
Chern-Simons terms are odd, whereas the mixed term is even. Consequently, time-reversal invariance requires $\nu_{qq}=\nu_{ss}=0$, while leaving $\nu_{qs}$ unconstrained.

Adding and subtracting the first two equations in
\eqref{eq:phys_general_effective_response_general} shows that their
simultaneous vanishing is equivalent to
\beq\label{eq:phys_general_joint_zero_conditions}
\begin{aligned}
\beta_{\ua}^2\mu_{1\ua}^2\mu_{3\da}
+\beta_{\da}^2\mu_{1\da}^2\mu_{3\ua}&=0,\\
\beta_{\ua}\beta_{\da}\mu_{1\ua}\mu_{1\da}\nu_3&=0.
\end{aligned}
\eeq
In the physically selected sector, both $\beta$ parameters and
both $\mu_1$ coefficients are nonzero.  Consequently,
\eqref{eq:phys_general_joint_zero_conditions} implies $\nu_3=0$. The bulk exchange conditions strengthen this result to
\beq\label{eq:phys_general_zero_response_family}
 \beta_\da=\beta_\ua=\beta\ne0,\qquad
 \mu_{1\da}=-\mu_{1\ua},\qquad
 \mu_{3\da}=-\mu_{3\ua},\qquad \nu_3=0.
\eeq
In particular, $K=\mu_{3\ua}\,\mathrm{diag}(1,-1)$ with $\mu_{3\ua}\ne0$, and both pure charge and spin responses vanish without any further
parameter tuning.  With $p=k\beta\mu_{1\ua}$,
\beq\label{eq:phys_general_mixed_charge_spin_response}
 \nu_{qq}=\nu_{ss}=0,\qquad
 \nu_{qs}=\frac{2k\beta^2\mu_{1\ua}^2}{\mu_{3\ua}}
 =\frac{2p^2}{k\mu_{3\ua}}\ne0.
\eeq
The resulting effective response is the mixed charge-spin
Chern-Simons (Abelian BF-type) term
\beq\label{eq:phys_general_effective_response}
 S_{\mathrm{eff}}[A^q,A^s]
 =\frac{\nu_{qs}}{2\pi}\int_M A^q\wedge dA^s.
\eeq
Since $\nu_{qs}$ has the sign of $\mu_{3\ua}$ for $k>0$, the chirality-alignment requirement $(K_{\mathrm{eff}})_{\sua\sua} \mu_{3\ua}>0$, together with positivity
$(K_{\mathrm{eff}})_{\sua\sua} v>0$, ensures that the sign of the mixed bulk response agrees
with the direction assigned to the corresponding edge layer.
Unlike the existence of the interaction, this sign matching is an
additional physical selection criterion.  The background fields
here are the candidate charge and spin sources of the restricted
Abelian sector; establishing their full microscopic couplings still
requires the gauge-covariant edge construction.

\subsubsection*{Background couplings in the normal-mode basis}

The diagonalization of the Gaussian boundary action does not generally
simultaneously diagonalize the couplings to the candidate charge and spin
backgrounds.  To make the statement precise, recall that on a locally
flat Abelian patch a group element $g_\i=e^{i\varphi^\i}$ gives the
connection one-form $a^\i=-i g_\i^{-1}dg_\i=d\varphi^\i$. For the boost transformation $\Phi=B(\xi)\widehat\Psi$, the local
one-form coordinates transform as $\mathbf a=B(\xi)\widehat{\mathbf a}$.
The source vectors in \eqref{eq:phys_general_A_charge_vector}
then become $B(\xi)^Tt_q$ and $B(\xi)^Tt_s$, while the $Z$-sector
Chern--Simons matrix transforms as $B(\xi)^T\mathsf K_ZB(\xi)$.
The matrix that diagonalizes the edge Hamiltonian need not
diagonalize these independent source couplings.  For the selected solution, the vectors $t_q=p(1,-1)^T$ and $t_s=p(1,1)^T$, with $p=k\beta\mu_{1\ua}$, obey
\beq\label{eq:phys_general_background_boost_vectors}
 B(\xi)^Tt_q=e^{-\xi}t_q,\qquad
 B(\xi)^Tt_s=e^{\xi}t_s.
\eeq
Each candidate background thus couples to both normal-mode directions;
likewise, a perturbation involving the upper-layer field alone has
components along both propagating modes.  The mixed boundary velocity
can therefore produce an off-diagonal \emph{dynamical} layer response
even though the Gaussian Hamiltonian is diagonal in the mode basis.
This observation does not, by itself, imply a new quantized interlayer
Hall coefficient.  Since $a^\i=d\varphi^\i$ is locally flat, the
complete coupling of arbitrary background gauge fields to the edge
cannot be inferred by substituting the pure-gauge form into the bulk
response alone; the required gauge-covariant boundary terms and global
compactification data must also be specified.  Further details are
given in Appendix~\ref{app:general_chiral_diagonalization}.

\subsection{Relation to interacting fractional quantum spin Hall edges}
The interacting, positive-energy family of solution \eqref{eq:selected_edge_conditions} in Section~\ref{sec:deformed_general_velocities} satisfies
\beq\label{eq:phys_general_FQSH_matching_conditions}
\begin{aligned}
&\Lambda=0,\qquad \Omega^{\da}=-\Omega^{\ua},\\
&v_{\da}=-v_{\ua},\qquad
\tilde v_{\da}=-\tilde v_{\ua}\ne0,\\
&\nu_{qq}=\nu_{ss}=0,\qquad \nu_{qs}\ne0,\qquad
\beta\ne0,\\
&(K_{\mathrm{eff}})_{\sua\sua}\,\mu_{3\ua}>0,\qquad (K_{\mathrm{eff}})_{\sua\sua}\,v>0,\qquad 0<|\tilde v|<|v|.
\end{aligned}
\eeq
Upon defining the right- and left-moving bosons by
$\phi_R=\varphi^{\ua}$ and $\phi_L=-\varphi^{\da}$, the quadratic
boundary action \eqref{eq:final_boundary_action_general_case} becomes\footnote{Because $\phi_L=-\varphi^\da$, exchange of the fields
$\phi_R\leftrightarrow\phi_L$ corresponds to the
\emph{signed} layer exchange
$\Phi\mapsto-P_{\rm ex}\Phi$, not to the direct exchange
$\Phi\mapsto P_{\rm ex}\Phi$ used in the bulk
anti-isometry discussion. Both satisfy the same Gaussian
anti-isometry for
$K_{\mathrm{eff}}=(K_{\mathrm{eff}})_{\sua\sua}\,\operatorname{diag}(1,-1)$,
but their realization on the complete bulk algebra, compact
operators and background fields must be specified separately.}
\beq\label{eq:phys_general_FQSH_edge_match}
\begin{aligned}
S_{\partial}=\frac{k}{4\pi}(K_{\mathrm{eff}})_{\sua\sua}\int dt\,d\phi\,\Big[
&\partial_\phi\phi_R(\partial_t-v\partial_\phi)\phi_R
+\partial_\phi\phi_L(-\partial_t-v\partial_\phi)\phi_L +2\tilde v\,\partial_\phi\phi_R\partial_\phi\phi_L\Big].
\end{aligned}
\eeq
Its Gaussian part coincides in form with the interacting helical
boson action of \cite{May-Mann2024}, with the identifications
$k(K_{\mathrm{eff}})_{\sua\sua}=\rho_{sH}$ and
$u=-\frac{k}{2\pi}(K_{\mathrm{eff}})_{\sua\sua}\tilde v$ in the normalization of
\eqref{eq:phys_general_FQSH_edge_match}.  The interaction remains
nonzero even though $\Lambda=0$, because the Hamiltonian mixing is
$(K_{\mathrm{eff}}V)_{\sua\sda}=(K_{\mathrm{eff}})_{\sua\sua}\tilde v$.
For $(K_{\mathrm{eff}})_{\sua\sua}v>0$ and $|\tilde v|<|v|$, the Hamiltonian is
positive definite and the normal-mode velocities are
$u_\pm=\pm\sqrt{v^2-\tilde v^2}$.
In the transformed basis the charge and spin coupling vectors have
symmetric and antisymmetric layer structures, respectively.
A complete identification of the background-coupled compact edge
theory additionally requires matching source normalizations, the
gauged boundary reduction, and the lattice of physical vertex
operators. In particular, the affine time-reversal transformation
$\phi_R\mapsto\phi_L$,
$\phi_L\mapsto\phi_R+\pi\sigma_{sH}$ used in \cite{May-Mann2024} would act in the original
fields as $\varphi^{\ua}\mapsto-\varphi^{\da}$ and
$\varphi^{\da}\mapsto-\varphi^{\ua}-\pi\sigma_{sH}$,
with reversed time arguments. Its constant shift is not fixed by
the derivative-only quadratic action; it encodes the action of time
reversal on the compact operators. Thus the local Gaussian correspondence and the
nonzero mixed charge-spin response do not alone establish equality
of the full compact theories.

The other integrable velocity patterns and their behavior under
positivity and time-reversal requirements are summarized in
Appendix~\ref{app:general_chiral_diagonalization}.

\section{Conclusions and Outlook}\label{section conclusions}

We have studied bilayer Abelian quantum Hall edges using a doubled
Chern--Simons theory based on the extended Nappi--Witten algebra.
Integrability of the boundary variation constrains the invariant
bilinear form and the boundary velocity matrix, while positivity,
time reversal, electromagnetic coupling of both layers, and
bulk--edge chirality alignment further restrict the admissible
propagating solutions. Focusing on a genuinely nonzero interlayer
current--current coupling singles out an interacting,
counterpropagating family. Its bulk interlayer pairing vanishes,
$\Lambda=0$, even though the boundary Hamiltonian retains a nonzero
mixed term $(K_{\mathrm{eff}}V)_{\sua\sda}$. The decoupled
zero-mixing edge is the limiting member of the same stable,
time-reversal-compatible structure, not a violation of the
bulk--edge chirality criterion.

For diagonal boundary conditions, our construction also reproduces
the quadratic edge theory of bilayer Laughlin and Halperin states with equal propagation velocities
\cite{NaudPryadkoSondhi2000,NaudPryadkoSondhi2001}, including the $(331)$ state. On the other hand, the quadratic theory obtained through mixed
boundary conditions also describes the interacting counter-propagating
modes considered in \cite{Barlas2018}, although in that case the two modes are associated with opposite mirror parities rather than with two layers related by time reversal.

The selected interaction is exactly marginal within the local,
derivative-only Gaussian theory. A hyperbolic transformation
removes the explicit mixed term in the normal-mode Hamiltonian in
the positive-energy regime, but it does not generally preserve the
primitive compactification lattice in the original coordinates.
Consequently, a perturbation localized to one physical layer
contains components along both collective modes and can produce an
interlayer dynamical response. The physical operator lattice must
be transformed consistently with the fields.

For direct exchange of the two complete Nappi--Witten copies,
time reversal requires opposite bilinear forms and opposite
layer velocities. In the propagating interacting
family, both the bulk anti-isometry and boundary integrability
independently imply $\Lambda=0$. Both layers couple to the candidate
electromagnetic background when $\beta\ne0$; the pure charge and
spin responses then vanish while a nontrivial mixed BF-type
coefficient survives.
Requiring the compact edge and bulk $Z$-sector coefficients to have
the same sign aligns the edge helicity with this bulk mixed
response. The selected Gaussian edge action coincides in form with
the interacting fractional quantum spin Hall edge theory. A full
identification of the compact, gauge-coupled phases additionally
requires matching the microscopic operator lattice, affine
time-reversal action, and boundary couplings to external sources.

It would be interesting to investigate whether our construction
can also be applied to other systems supporting counter-propagating
edge modes, such as graphene electron-hole bilayers
\cite{SanchezYamagishi2017} and bosonic integer quantum Hall
states \cite{SenthilLevin2013}.

Our construction is restricted to quadratic edge actions and does
not capture interlayer electron tunneling, which gives rise to
the chiral sine-Gordon theory in bilayer FQH states
\cite{NaudPryadkoSondhi2000,NaudPryadkoSondhi2001}. Interestingly, analogous deformations, along with the associated Berezinskii-Kosterlitz-Thouless (BKT) phase transitions driven by worldsheet vortex condensation, have been extensively studied from a formal perspective in two-dimensional conformal field theory and worldsheet string theory, notably in gravitational sine-Gordon and sine-Liouville models \cite{Hsu:1992cm, Fukuda:2001jd, Kazakov:2000pm, Fateev:2017vup, Giveon:2001up, Hori:2001ax}. Clarifying how these bulk worldsheet structures and BKT-type renormalization group flows map onto the bulk-to-boundary correspondence of Chern-Simons theory and interlayer tunneling in the FQHE, and providing a geometric description of such interactions, as well as of superconducting pairing at the edge \cite{Repellin2018}, remains an intriguing direction for future work.

Our results suggest several extensions. In particular, the
nonrelativistic supergeometry developed for the Moore--Read state
\cite{Salgado-Rebolledo:2021nfj}, with its supersymmetric edge
boson and Majorana mode \cite{Yang}, motivates a doubled
supergeometric treatment of non-Abelian bilayers. This could
provide a geometric perspective on the half-integer fractional
quantum spin Hall edges considered in \cite{May-Mann2024},
including their interacting helical Majorana fixed points.
\acknowledgments

G.P. acknowledges the support from national funds from FCT -- Funda\c{c}\~ao para a Ci\^encia e Tecnologia, I.P.,
in the framework of the project UID/04564/2025,
with DOI identifier \href{https://doi.org/10.54499/UID/04564/2025}{10.54499/UID/04564/2025}. A.R. would like to thank APCTP for its hospitality during his visit in the final stages of this work. P.S.-R. and Y.-K.H. have been supported by an appointment to the JRG Program at the Asia Pacific Center for Theoretical Physics (APCTP) through the Science and Technology Promotion Fund and the Lottery Fund of the Korean Government, as well as by the National Research Foundation of Korea (NRF) grant funded by the Korean Government (MSIT) (No.~RS-2026-25499707). P.S.-R. and Y.-K.H. have also received support from the Korean local governments of Gyeongsangbuk-do Province and Pohang City. P.S.-R. thanks the University of Rijeka for its hospitality during his research visit in connection with this work. The authors acknowledge the use of OpenAI's ChatGPT 6 and Claude Fable 5.2 for assistance with language editing, manuscript organization, and an extensive literature survey; all scientific content and conclusions remain the responsibility of the authors.

\begin{appendix}
\section{Compact gauge directions and the two Abelian bilinear forms}
\label{app:interpret_global}

The Lie algebra \eqref{NWu12L} does not uniquely determine the global
structure of the gauge group. One possible completion is
\beq\label{eq:interpret_group}
 G_{\mathrm{glob}}=
 \bigl(\widetilde{\mathrm{NW}}\times U(1)_Y\bigr)_{\ua}
 \times
 \bigl(\widetilde{\mathrm{NW}}\times U(1)_Y\bigr)_{\da},
 \qquad
 \Gamma_Y=\mathbb ZY^{\ua}\oplus\mathbb ZY^{\da}.
\eeq
Here $\widetilde{\mathrm{NW}}$ denotes the simply connected
Nappi-Witten group and $Y^{\i}$ generates a primitive compact circle,
$\exp(2\pi Y^{\i})=1$, in a convention where the compact-generator
normalization is understood. The $J^{\i}$, $P_a^{\i}$, and $T^{\i}$
directions are noncompact in this completion. Other global choices
may lead to different level and operator lattices. The compact
$U(1)_Y^2$ factor makes $\varphi^{\i}$ an angular coordinate with
projected periodicity
\beq\label{eq:interpret_compactification}
 \varphi^{\i}\sim\varphi^{\i}+2\pi.
\eeq
This is a statement about the compact coordinate, rather than an
independent identification of $\varphi^{\i}$ at fixed $\theta^{\i}$.

Indeed, the change of basis introduced in Section \ref{sec:CS},
$Z^{\i}=Y^{\i}-\beta_{\i}J^{\i}$, gives
\beq\label{eq:interpret_global_basis}
 \omega^{\i}J^{\i}+a^{\i}Z^{\i}
 =b^{\i}J^{\i}+a^{\i}Y^{\i},
 \qquad b^{\i}=\omega^{\i}-\beta_{\i}a^{\i}.
\eeq
Thus $a^{\i}$ is the coefficient of the compact $Y^{\i}$
direction, whereas $b^{\i}$ is the coefficient of the noncompact
$J^{\i}$ direction. In the Gauss parametrization \eqref{eq:Gauss_decomp},
the corresponding coordinates are $\varphi^{\i}$ and
$X^{\i}=\theta^{\i}-\beta_{\i}\varphi^{\i}$. The full primitive
identification in the original coordinates is
\beq\label{eq:interpret_twisted_identification}
 (\theta^{\i},\varphi^{\i})
 \sim(\theta^{\i}+2\pi\beta_{\i},\varphi^{\i}+2\pi),
\eeq
which leaves $X^{\i}$ invariant. Accordingly, the global completion
does not require $\beta_{\i}\in\mathbb Z$; an integrality condition
on $\beta_{\i}$ would require additional identifications not imposed
here.

The theory contains distinct Abelian bilinear forms. In the $Z$
basis, Section \ref{sec:CS} defines
$M_{\si\sj}=\langle J^{\i}J^{\j}\rangle$,
$N_{\si\sj}=\langle J^{\i}Z^{\j}\rangle$, and
$K_{\si\sj}=\langle Z^{\i}Z^{\j}\rangle$.
In the compact $Y$ basis, the same section defines
$C_{\si\sj}=\langle J^{\i}Y^{\j}\rangle$ and
$D_{\si\sj}=\langle Y^{\i}Y^{\j}\rangle$.
For independent $\beta_{\i}$, let
$B_\beta=\operatorname{diag}(\beta_{\ua},\beta_{\da})$.
The basis transformation implies
\beq\label{eq:interpret_abelian_general_beta}
 C=N+MB_\beta,
 \qquad
 D=K+B_\beta N+N^TB_\beta+B_\beta MB_\beta.
\eeq
In the nonzero mixed-velocity branch, boundary integrability enforces
$\beta_{\ua}=\beta_{\da}=\beta$, and the matrix of the reduced
boundary kinetic term in Section \ref{sec:deformed_general_velocities}
is therefore
\beq\label{eq:interpret_Keff_equals_D}
 K_{\mathrm{eff}}=D
 =K+\beta(N+N^T)+\beta^2M.
\eeq
This follows also from
$\theta^{\i}J^{\i}+\varphi^{\i}Z^{\i}
 =X^{\i}J^{\i}+\varphi^{\i}Y^{\i}$:
the reduced $\varphi^{\i}$ fields parametrize the compact $Y$
directions. In contrast, the flat spin connection restriction
\eqref{eq:Kmatrix_action} uses the $Z$-basis matrix
$K=\langle ZZ\rangle$. In particular, the assumption
$\det K\ne0$ required to integrate out $a^{\i}$ in
Section \ref{sec:phys_general_A_response} is distinct from
nondegeneracy of the full invariant bilinear form. In fact,
\beq\label{eq:interpret_Omega_determinant}
 \det\Omega=(\mu_{1\ua}\mu_{1\da})^4\det D,
\eeq
so that $\det\Omega\ne0$ requires
$\mu_{1\ua}\mu_{1\da}\ne0$ and $\det D\ne0$, but does not
by itself require $\det K\ne0$.

The global definition of Chern-Simons theories
with compact gauge groups imposes quantization conditions on their levels \cite{DijkgraafWitten1990}. For the primitive compact $U(1)_Y^2$ subgroup of the
Chern-Simons theory \eqref{CSaction}, the corresponding
Chern-Simons matrix is
\begin{equation}\label{eq:interpret_Ktop}
 \mathsf K_Y=k D,
 \qquad \mathsf K_Y=\mathsf K_Y^T,
 \qquad (\mathsf K_Y)_{\si\sj}\in\mathbb Z.
\end{equation}
The overall minus sign is retained outside this matrix in the
action; changing the orientation convention reverses the associated
response signs. The matrix $\mathsf K_Y$ should be distinguished from
$\mathsf K_Z=k K$ in \eqref{eq:phys_general_A_bulk}, whose
inverse enters the flat spin connection response. For the compact
Abelian theory to be defined without a spacetime spin structure,
the diagonal entries of $\mathsf K_Y$ must be even. On a spin
manifold, odd diagonal entries are permitted. With the standard
compact Abelian charge lattice, local excitations have vectors
$\ell=\mathsf K_Y n$, $n\in\mathbb Z^2$, and their exchange phases
are $\pi n^T\mathsf K_Y n$ modulo $2\pi$. Even diagonal entries
therefore give bosonic local excitations, while odd diagonal entries
allow fermionic ones. The global completion
\eqref{eq:interpret_group} makes these compact-subgroup conditions
natural but does not, by itself, establish that the full
noncompact gauge theory is a unitary, finite-dimensional topological
field theory.

A further distinction is relevant to the charge-spin response. The fields $A^{\i}$ multiply the noncompact $T^{\i}$ generators
in \eqref{bilayerconnection}, whereas the primitive compact lattice
is generated by $Y^{\i}$. In particular,
$\langle T^{\i},Y^{\j}\rangle=0$, while
$\langle T^{\i},Z^{\j}\rangle=
\delta^{\si\sj}\beta_{\i}\mu_{1\i}$.
Consequently, the compact $Y$-sector level matrix and the restricted
charge-spin response coefficients are not interchangeable. An
identification of $A^q,A^s$ as globally normalized electromagnetic
and spin $U(1)$ connections requires additional information about
their allowed gauge transformations and physical charge lattice.

In general, the compact and noncompact sectors can interact through
$C=\langle JY\rangle$. The case $C=0$ is especially simple:
the central $Y$ sector is orthogonal to the Nappi-Witten sector and
the classical Chern-Simons action factorizes accordingly. For
$C\ne0$, the compact-subgroup restriction $\mathsf K_Y=k D$
remains meaningful, but full quantum bulk-edge matching must also
account for the noncompact gauge fields and global zero modes.
Finally, a linear transformation of primitive compact edge fields
must lie in $GL(2,\mathbb Z)$ to preserve their identification
lattice. In the opposite-sign layer-exchange branch,
$D=\operatorname{diag}(d,-d)$, the signed and unsigned exchanges
$\pm P_{\rm ex}$ satisfy
$(\pm P_{\rm ex})^TD(\pm P_{\rm ex})=-D$ and preserve the
primitive lattice. By contrast, the continuous eigenvector and
hyperbolic transformations used to diagonalize the Gaussian
Hamiltonian do not generally preserve that lattice; the operator
lattice must be transformed along with the fields. The constant
shift in the affine time-reversal operation discussed in
Section \ref{sec:phys_general_A_response} depends on the action
of time-reversal on local compact vertex operators and is not fixed
by the quadratic action alone.

\section{General diagonalization, residual interactions, and compact edge operators}
\label{app:general_chiral_diagonalization}

Here we distinguish diagonalization of the local Gaussian action from a
change of basis preserving the primitive lattice of compact edge fields.
The discussion applies to either sign of $\det K_{\mathrm{eff}}$ and
includes the exceptional nondiagonalizable velocity matrices.  Throughout,
$K_{\mathrm{eff}}$ is real, symmetric, and nondegenerate, and the mixed
boundary conditions obey the integrability identity
\beq\label{eq:app_general_compatibility}
 K_{\mathrm{eff}}V=V^TK_{\mathrm{eff}}.
\eeq
Under any constant real invertible field transformation
$\Phi=F\Psi$, the two quadratic forms and the velocity matrix transform as
\beq\label{eq:app_general_F_transform}
 K_F=F^TK_{\mathrm{eff}}F,\qquad
 H_F=F^TK_{\mathrm{eff}}VF,\qquad
 V_F=F^{-1}VF,\qquad H_F=K_FV_F.
\eeq
The off-diagonal entry of $H_F$ is the coefficient of a mixed
spatial-current interaction in that field basis.  In contrast, if
$V_F$ has distinct real diagonal entries, then
\eqref{eq:app_general_compatibility} implies that $K_F$ is diagonal
as well.  Thus an explicit mixed quadratic term cannot remain between
genuine distinct-velocity normal modes, although the original
interaction remains encoded in their relation to the physical layer fields.

\subsection{Other integrable velocity patterns and normal-mode classification}
\label{app:other_velocity_patterns}

Before imposing the direct-exchange symmetry and the requirement of
a nonzero interlayer interaction, the velocity matrix admits three
patterns: $\tilde v_\ua\tilde v_\da>0$,
$\tilde v_\ua\tilde v_\da<0$, and
$\tilde v_\ua=\tilde v_\da=0$.  The nondegeneracy of the full
bilinear form prevents exactly one of the two mixed velocities from
vanishing: the $(J,T)$ component of
\eqref{eq:Integrability_conds_expanded} gives
$\tilde v_\ua\mu_{1\ua}=\tilde v_\da\mu_{1\da}$ with
$\mu_{1\i}\ne0$.

Using the definition \eqref{eq:genvel_velocity_parameters}, the eigenvalues of $V$ are
\beq
u_\pm=\bar v\pm q.
\eeq
For nonzero mixed velocities, the velocity matrix has two distinct
real eigenvalues precisely when\footnote{The case $q=0$ must be
considered separately, since a repeated eigenvalue may correspond
either to a Jordan block or to a diagonalizable matrix. See Appendix \ref{app:general_chiral_diagonalization}} $q^2>0$.   
The two modes counterpropagate when
\beq\label{eq:genvel_counterprop}
u_+u_- =v_\ua v_\da-\tilde{v}_\ua\tilde{v}_\da<0.
\eeq
We first consider $\tilde v_\ua\tilde v_\da\neq0$.  Then the two columns
\beq\label{eq:genvel_eigenvectors}
 e_\pm=\mathcal N_\pm
 \begin{pmatrix}\tilde v_\ua\\ \pm q-\Delta\end{pmatrix},
 \qquad \mathcal N_\pm\neq0,
\eeq
are eigenvectors of $V$ with eigenvalues $u_\pm$, respectively.  Let
$E=(e_+,e_-)$ and define the normal-mode fields by
\beq\label{eq:genvel_E_fields}
\Phi=E\Psi,\qquad
\Psi=\begin{pmatrix}\varphi_+\\\varphi_-\end{pmatrix},\qquad
E^{-1}VE=\begin{pmatrix}u_+&0\\0&u_-\end{pmatrix}.
\eeq
There is no sign restriction on $\tilde v_\ua$ or $\tilde v_\da$ in
\eqref{eq:genvel_eigenvectors}.

The integrability condition \eqref{eq:const3_components} leads to
\beq\label{eq:genvel_eff_compatibility}
\tilde v_\ua(K_{\mathrm{eff}})_{\sua\sua}
-\tilde v_\da(K_{\mathrm{eff}})_{\sda\sda}
=2\Delta(K_{\mathrm{eff}})_{\sua\sda},
\eeq
which in turn results in the identity $K_{\mathrm{eff}}V=V^TK_{\mathrm{eff}}$. It follows that
\beq
(u_+-u_-)e_+^TK_{\mathrm{eff}}e_-=0,
\eeq
and, assuming $u_+\neq u_-$, we consequently have that $E^TK_{\mathrm{eff}}E$ is diagonal. We denote its diagonal
entries by $\kappa_\pm=e_\pm^TK_{\mathrm{eff}}e_\pm$.

For arbitrary real normalization constants $\mathcal N_\pm$, the
kinetic coefficients are directly
\beq\label{eq:genvel_kappa_quadratic}
\begin{aligned}
\kappa_\pm=\mathcal N_\pm^2\big[&
\tilde v_\ua^2(K_{\mathrm{eff}})_{\sua\sua}
+2\tilde v_\ua(\pm q-\Delta)(K_{\mathrm{eff}})_{\sua\sda}+(\pm q-\Delta)^2(K_{\mathrm{eff}})_{\sda\sda}
\big].
\end{aligned}
\eeq
The eigenvectors may be rescaled independently.  A convenient real choice,
which is defined for either sign of the mixed-velocity product is
\beq\label{eq:genvel_real_normalization}
\mathcal N_\pm
=\frac{1}{\sqrt{4q\,\left|\tilde v_\ua(q\mp\Delta)\right|}}.
\eeq
The factors under the square roots are strictly positive in the present
nondegenerate, real-eigenvalue branch.  Direct substitution gives the normal modes in \eqref{eq:genvel_kappa_general}
\beq
\begin{aligned}
\kappa_\pm={}&
\operatorname{sgn}\!\left[\tilde v_\ua(q\mp\Delta)\right]
\bigg[
\frac{\tilde v_\ua(K_{\mathrm{eff}})_{\sua\sua}
      +\tilde v_\da(K_{\mathrm{eff}})_{\sda\sda}}
     {4\tilde v_\ua\tilde v_\da}
\pm \frac{q(K_{\mathrm{eff}})_{\sua\sda}}
            {2\tilde v_\ua\tilde v_\da}
\bigg],
\end{aligned}
\eeq
where the upper and lower sign inside the square brackets is chosen for
$\kappa_+$ and $\kappa_-$ respectively and $\kappa_+\kappa_-=
\det K_{\mathrm{eff}}/(4|\tilde v_\ua\tilde v_\da|)$.
The normal-mode Hamiltonian is positive definite precisely when
$\kappa_+u_+>0$ and $\kappa_-u_->0$; the existence of real
velocities alone is insufficient.

\subsubsection*{Class 1:  $\tilde{v}_\ua \tilde{v}_\da>0$}

In this case, we always have $q^2=\Delta^2+\tilde v_\ua\tilde v_\da>0$. The two real normal modes therefore exist for all nonzero mixed velocities in this class. Their kinetic coefficients are
\begin{equation}\label{eq:coupling_matrix_normal_mode_action}
 \kappa_\pm
=
\frac{\tilde{v}_\ua (K_{\mathrm{eff}})_{\sua\sua}+\tilde{v}_\da (K_{\mathrm{eff}})_{\sda\sda}}{4w^2}
\pm q\frac{(K_{\mathrm{eff}})_{\sua\sda}}{2w^2},\qquad w=\sqrt{\tilde{v}_\ua \tilde{v}_\da}.
\end{equation}
Mixed boundary conditions therefore split the two propagation velocities, producing normal modes with velocities $\bar{v}+q$ and $\bar{v}-q$. The Hamiltonian can be positive definite
for co- or counterpropagating modes, depending on
$K_{\mathrm{eff}}V$; its signature is not fixed solely by the
sign of the mixing velocities. Nevertheless, this family has no
real anti-isometry of the \emph{full} nondegenerate doubled
bilinear form.  To see this, the integrability condition $\tilde v_\ua\mu_{1\ua}= \tilde v_\da\mu_{1\da}$ implies that $\mu_{1\ua}$ and $\mu_{1\da}$ have the same sign. Consequently, the four directions associated with $P_a^\ua$ and $P_a^\da$ form a definite subspace. On the other hand, the restriction of the bilinear form to the four-dimensional subspace spanned by $(J^\ua,J^\da,T^\ua,T^\da)$ is
$\bigl(\begin{smallmatrix}M&-\mathcal{M}_\vartheta\\
-\mathcal{M}_\vartheta &0\end{smallmatrix}\bigr)$. This block has signature $(2,2)$ because $\mathcal{M}_{\vartheta}$ is invertible. By a congruence transformation, its couplings to the remaining two central directions can be eliminated without changing the inertia of $\Omega$. Thus, if both $\mu_1$ coefficients are positive, $\Omega$ has at least six positive directions; if both are negative, it has at least six negative directions. In neither case can its signature be $(5,5)$. Thus Gaussian exchange of some normal modes does not furnish time reversal of the full theory.

\subsubsection*{Class 2:  $\tilde{v}_\ua \tilde{v}_\da<0$}
For $\tilde v_\ua\tilde v_\da<0$, distinct real eigenvelocities require
\beq
 \Delta^2>-\tilde v_\ua\tilde v_\da,\qquad 0<q<|\Delta|.
\eeq
The normalized kinetic coefficients reduce to
\beq
\begin{aligned}
\kappa_\pm=\pm\frac{\operatorname{sgn}(\tilde v_\ua\Delta)}
{4|\tilde v_\ua\tilde v_\da|}\Big[
\tilde v_\ua(K_{\mathrm{eff}})_{\sua\sua}
+\tilde v_\da(K_{\mathrm{eff}})_{\sda\sda}
\pm2q(K_{\mathrm{eff}})_{\sua\sda}\Big].
\end{aligned}
\eeq
At $\Delta^2+\tilde{v}_\ua\tilde{v}_\da=0$,
with both mixed velocities nonzero, the matrix $V-\bar v I_2$
is nonzero and nilpotent, and hence $V$ has a nontrivial Jordan
block.  For $\Delta^2+\tilde{v}_\ua\tilde{v}_\da<0$
its eigenvalues form a nonreal complex-conjugate pair.
Neither regime admits two independent real propagating normal modes.  Direct layer-exchange time reversal
selects the equal-and-opposite mixed velocities and diagonal
velocities. The nonzero
interaction, positivity, nondegeneracy, electromagnetic coupling,
and chirality alignment conditions then lead to the family of \eqref{eq:selected_edge_conditions} analyzed in the main text. Here, the velocities become
\beq
u_\pm=\pm\sqrt{v^2-\tilde{v}^2},\qquad 0<|\tilde{v}|<|v|,
\eeq
which recovers the opposite-chirality, layer-exchange-compatible
limiting branch.\footnote{The condition
$0<|\tilde v|<|v|$ applies only after the specializations
$\tilde v_\da=-\tilde v_\ua$ and $v_\da=-v_\ua$.
When $|\tilde v|=|v|\ne0$ the velocity matrix has a
nontrivial Jordan block, while for $|\tilde v|>|v|$ its
eigenvalues are nonreal.  For general nonzero mixed velocities
the corresponding criterion is $q^2>0$.  These obstructions
concern simultaneous real diagonalization of the kinetic and
Hamiltonian terms; the symmetric Hamiltonian form alone can always
be diagonalized by a real orthogonal congruence.  The full
analysis, including definite $K_{\mathrm{eff}}$ and the compact
field lattice, is in Appendix~\ref{app:general_chiral_diagonalization}.} 

\subsubsection*{Class 3:  $\tilde{v}_\ua =\tilde{v}_\da=0$}
When $\tilde v_\ua=\tilde v_\da=0$ the velocity matrix is
$V=\mathrm{diag}(v_\ua,v_\da)$, and integrability reduces to
\beq\label{eq:genvel_no_mixed_velocities}
 (v_\ua-v_\da)\Lambda=0.
\eeq
If $v_\ua\ne v_\da$, then $\Lambda=0$ and
$K_{\mathrm{eff}}$ is diagonal.  Energy positivity requires
both $(K_{\mathrm{eff}})_{\sua\sua}v_\ua>0$ and
$(K_{\mathrm{eff}})_{\sda\sda}v_\da>0$.
If the two velocities coincide, $V=vI_2$ remains diagonalizable (there is
no Jordan obstruction), and positivity requires
$vK_{\mathrm{eff}}>0$.  In particular, a stable direct-exchange
time-reversal-compatible solution exists with
\beq\label{eq:app_general_decoupled_TR}
\begin{gathered}
 K_{\mathrm{eff}}= (K_{\mathrm{eff}})_{\sua\sua}\operatorname{diag}(1,-1),\qquad
 K=\mu_{3\ua}\operatorname{diag}(1,-1),\\
 V=v\,\operatorname{diag}(1,-1),\qquad
 (K_{\mathrm{eff}})_{\sua\sua}v>0,\quad (K_{\mathrm{eff}})_{\sua\sua}\mu_{3\ua}>0,\quad \beta\ne0.
\end{gathered}
\eeq
The full bilinear form may be nondegenerate, and both layers can
couple to the electromagnetic background in this solution.  Thus
it satisfies the five physical conditions in the main text;
\emph{it is excluded from the interacting family only because}
$\tilde v_\ua=\tilde v_\da=0$, so its mixed boundary
current--current interaction vanishes.  It is the continuous
$\tilde v\to0$ endpoint of the edge theory \eqref{eq:genvel_marginal_hamiltonian}.

The preceding analysis is independent of the signature of
$K_{\mathrm{eff}}$.  For $\det K_{\mathrm{eff}}>0$ the
real-eigenmode diagonalization can be implemented by an orthogonal
rotation after kinetic normalization; for
$\det K_{\mathrm{eff}}<0$ a hyperbolic boost is appropriate.
The remaining subsections give those transformations explicitly.

\subsection{Indefinite kinetic form and hyperbolic transformations}

Suppose $\det K_{\mathrm{eff}}<0$.  Denote its eigenvalues by
$\lambda_+>0>\lambda_-$ and let $Q$ be an orthogonal matrix whose
columns are their corresponding eigenvectors.  Setting
$d=\sqrt{-\det K_{\mathrm{eff}}}>0$, the explicit choice
\beq\label{eq:app_general_R0_spectral}
 R_0=Q\begin{pmatrix}
 \sqrt{d/\lambda_+}&0\\
 0&\sqrt{d/(-\lambda_-)}
 \end{pmatrix}
\eeq
satisfies
\beq\label{eq:app_general_R0_metric}
 R_0^TK_{\mathrm{eff}}R_0=d\,\mathrm{diag}(1,-1).
\eeq
In the chiral coordinates $\Phi=R_0\Psi_0$, the transformed velocity
matrix $V_0=R_0^{-1}VR_0$ must obey
$\mathrm{diag}(1,-1)V_0=V_0^T\mathrm{diag}(1,-1)$.
It therefore has the general structure
\beq\label{eq:app_general_V0}
 V_0=\begin{pmatrix}
 \bar v+v_*&s_*\\
 -s_*&\bar v-v_*
 \end{pmatrix}.
\eeq
Here $v_*$ and $s_*$ are the relative velocity and mixed-velocity
coefficient \emph{in the chosen chiral reference basis}; they are not
additional physical couplings.  Different admissible choices of $R_0$
change these quantities, whereas the invariant discriminant is
\beq\label{eq:app_general_discriminant}
 v_*^2-s_*^2
 =\Delta^2+\tilde v_\ua\tilde v_\da=q^2.
\eeq

An explicit expression in terms of the original parameters can be
given on the coordinate patch $(K_{\mathrm{eff}})_{\sua\sua}>0$.
In that patch one may choose
\beq\label{eq:app_general_R0_triangular}
 R_0=\begin{pmatrix}
 \displaystyle\sqrt{\frac{d}{(K_{\mathrm{eff}})_{\sua\sua}}}
 &\displaystyle -\frac{(K_{\mathrm{eff}})_{\sua\sda}}
 {\sqrt{d(K_{\mathrm{eff}})_{\sua\sua}}}\\[9pt]
 0&\displaystyle\sqrt{\frac{(K_{\mathrm{eff}})_{\sua\sua}}{d}}
 \end{pmatrix}.
\eeq
Using the compatibility condition in
\eqref{eq:genvel_eff_compatibility}, its transformed velocity
coefficients are
\beq\label{eq:app_general_vstar_sstar}
 \begin{aligned}
 v_*&=\Delta+
 \frac{(K_{\mathrm{eff}})_{\sua\sda}}
 {(K_{\mathrm{eff}})_{\sua\sua}}\,\tilde v_\da,\\[3pt]
 s_*&=-\frac{\sqrt{-\det K_{\mathrm{eff}}}}
 {(K_{\mathrm{eff}})_{\sua\sua}}\,\tilde v_\da.
 \end{aligned}
\eeq
For other coordinate patches, the spectral construction
\eqref{eq:app_general_R0_spectral} remains valid.

A further kinetic-form-preserving transformation is the boost
\beq\label{eq:app_general_boost}
 \Psi_0=B(\vartheta)\Psi_\vartheta,\qquad
 B(\vartheta)=\begin{pmatrix}
 \cosh\vartheta&\sinh\vartheta\\
 \sinh\vartheta&\cosh\vartheta
 \end{pmatrix},\qquad
 B^T\mathrm{diag}(1,-1)B=\mathrm{diag}(1,-1).
\eeq
The velocity matrix retains the form \eqref{eq:app_general_V0},
with transformed coefficients
\beq\label{eq:app_general_residual_coeffs}
 \begin{aligned}
 v_\vartheta&=v_*\cosh(2\vartheta)
                 +s_*\sinh(2\vartheta),\\
 s_\vartheta&=s_*\cosh(2\vartheta)
                 +v_*\sinh(2\vartheta).
 \end{aligned}
\eeq
Writing $\Psi_\vartheta=(\psi_{\vartheta,1},
\psi_{\vartheta,2})^T$, the complete action is
\beq\label{eq:app_general_residual_action}
\begin{aligned}
 S_\partial=\frac{kd}{4\pi}\int dt\,d\phi\,\Big[&
 \partial_t\psi_{\vartheta,1}\partial_\phi\psi_{\vartheta,1}
 -\partial_t\psi_{\vartheta,2}\partial_\phi\psi_{\vartheta,2}\\
 &-(\bar v+v_\vartheta)
       (\partial_\phi\psi_{\vartheta,1})^2
 -(v_\vartheta-\bar v)
       (\partial_\phi\psi_{\vartheta,2})^2\\
 &-2s_\vartheta\,
   \partial_\phi\psi_{\vartheta,1}
   \partial_\phi\psi_{\vartheta,2}\Big].
\end{aligned}
\eeq
Thus the mixed-current interaction is visible for a generic
$\vartheta$.  If $s_*\ne0$, its removal requires
\beq\label{eq:app_general_boost_condition}
 \tanh(2\xi)=-\frac{s_*}{v_*}.
\eeq
A finite real solution exists precisely when $0<|s_*|<|v_*|$.
For $s_*=0$ the action is already diagonal in the chosen chiral
reference basis.  When $|s_*|=|v_*|\ne0$, $V_0-\bar v I_2$
is a nonzero nilpotent matrix, so $V_0$ has a nontrivial Jordan
block.  When $|s_*|>|v_*|$, the velocities are a complex-conjugate
pair.  Neither case admits a real diagonalization into two independent
propagating chiral modes.  These alternatives correspond precisely to
$q^2=0$ (excluding $V=\bar v I_2$) and $q^2<0$, respectively.
A real symmetric Hamiltonian matrix can of course be diagonalized
\emph{by itself}; the obstruction concerns simultaneous diagonalization
of the kinetic and Hamiltonian forms into independent chiral modes.

The interacting, opposite-sign bulk-coupling solution selected in Section~\ref{sec:deformed_general_velocities}
illustrates this construction without an additional preliminary
basis change.  If
$\tilde v_\ua=-\tilde v_\da=\tilde v\ne0$,
$\Omega^\da=-\Omega^\ua$, and $\Lambda=0$, then
$K_{\mathrm{eff}}=d\,\mathrm{diag}(1,-1)$.
For the stable orientation $d>0$, one may choose $R_0=I_2$,
so $v_*=\Delta$ and $s_*=\tilde v$; if $d<0$,
the positive kinetic direction is instead chosen by a
preliminary interchange of coordinates.
The general diagonalization criterion is therefore
$0<|\tilde v|<|\Delta|$.  Only upon further setting
$v_\da=-v_\ua$ in the usual convention, so that
$\bar v=0$ and $\Delta=v_\ua$, does this reduce to
$0<|\tilde v|<|v_\ua|$.  The conditions on the bulk
couplings and mixed velocities do not themselves require
$\bar v=0$ or time-reversal invariance.

\subsection{Definite kinetic form and orthogonal transformations}

For completeness, suppose $\det K_{\mathrm{eff}}>0$.  The real
symmetric matrix $K_{\mathrm{eff}}$ is then either positive or
negative definite.  Write its two eigenvalues as $\lambda_1,\lambda_2$
with common sign $\epsilon=\pm1$, choose their orthonormal
eigenvectors as the columns of $Q$, and set
$d=\sqrt{\det K_{\mathrm{eff}}}>0$.  The transformation
\beq\label{eq:app_general_definite_R0}
 R_0=Q\,\mathrm{diag}
 \left(\sqrt{\frac{d}{|\lambda_1|}},
       \sqrt{\frac{d}{|\lambda_2|}}\right)
\eeq
gives $R_0^TK_{\mathrm{eff}}R_0=\epsilon d I_2$.
Consequently, $V_0=R_0^{-1}VR_0$ is symmetric by
\eqref{eq:app_general_compatibility} and has real eigenvalues.
An orthogonal rotation $O\in O(2)$ diagonalizes it.  More
explicitly, writing
\beq\label{eq:app_general_definite_velocity}
 V_0=\begin{pmatrix}\bar v+\delta_0&\sigma_0\\
                         \sigma_0&\bar v-\delta_0\end{pmatrix},
 \qquad
 O(\alpha)=\begin{pmatrix}
 \cos\alpha&-\sin\alpha\\
 \sin\alpha&\cos\alpha
 \end{pmatrix},
\eeq
its off-diagonal entry in $O^TV_0O$ is
$\sigma_0\cos(2\alpha)-\delta_0\sin(2\alpha)$.
It vanishes for
$\delta_0\sin(2\alpha)=\sigma_0\cos(2\alpha)$,
with the obvious limiting choice when $\delta_0=0$.
The eigenvelocities are
$\bar v\pm\sqrt{\delta_0^2+\sigma_0^2}$.
Hence $F=R_0O$ simultaneously diagonalizes the kinetic and
Hamiltonian quadratic forms.  No Lorentzian Jordan obstruction
occurs in this case, including when $V_0$ is proportional to the
identity.  This definite-signature sector is permitted in the general
integrable theory (notably for some same-sign mixed velocities), but it cannot describe the
nondegenerate opposite-sign, direct-layer-exchange branch, for which
$K_{\mathrm{eff}}=\mathrm{diag}(d,-d)$ and
$\det K_{\mathrm{eff}}<0$.  It also cannot admit a real edge
anti-isometry $W^TK_{\mathrm{eff}}W=-K_{\mathrm{eff}}$.

\subsection{Compactification, microscopic operators, and background sources}

Neither $R_0$ nor the final diagonalizing matrix is generally an
automorphism of the compactification lattice.  If the original
physical compactifications are specified by
$\Phi\sim\Phi+\gamma$, $\gamma\in\Gamma_\Phi$, then for
$\Phi=F\Psi$ the same physical theory has
\beq\label{eq:app_general_lattice_transform}
 \Psi\sim\Psi+F^{-1}\gamma,
 \qquad \gamma\in\Gamma_\Phi,
 \qquad \Gamma_\Psi=F^{-1}\Gamma_\Phi.
\eeq
The lattice of allowed vertex operators transforms dually:
\beq\label{eq:app_general_vertex_transform}
 \mathcal O_\ell=e^{i\ell^T\Phi}
 =e^{i(F^T\ell)^T\Psi}.
\eeq
This changes neither the physical quasiparticle content nor the
bulk topological data. It changes how a fixed microscopic operator
decomposes into propagating modes. In an indefinite, nonchiral
kinetic sector an interaction-dependent hyperbolic boost generally
changes scaling dimensions and tunneling exponents. By contrast,
at fixed definite $K_{\mathrm{eff}}$ the remaining velocity-diagonalizing
transformation is orthogonal after kinetic normalization, so the
total Gaussian scaling dimension of a fixed vertex operator does
not change merely because that basis is rotated. The velocities
and mode decompositions may nevertheless change in either sector.
For a primitive $\Gamma_\Phi=2\pi\mathbb Z^2$, the changes of
coordinates that preserve the \emph{same coordinate lattice} form
$GL(2,\mathbb Z)$.  A general real diagonalizing matrix need not
belong to this group; it is nevertheless a valid change of variables
when the lattice $F^{-1}\Gamma_\Phi$ and its dual lattice of
vertex charges are carried along.  It would be a different compact
theory to impose fresh independent $2\pi$ periods in the new
coordinates instead.

In the interacting solution of the marginal-deformation remark, with
$\Phi=B(\xi)\widehat\Psi$ and $\xi\ne0$, one has
\beq\label{eq:app_general_boost_lattice}
 \widehat\Psi\sim\widehat\Psi
       +2\pi B(-\xi)n,\qquad n\in\mathbb Z^2.
\eeq
In particular, shifting $\varphi^\ua$ by $2\pi$ shifts
$\widehat\varphi_+$ by $2\pi\cosh\xi$ and
$\widehat\varphi_-$ by $-2\pi\sinh\xi$.
A nontrivial real boost $B(\xi)$ does not belong to
$GL(2,\mathbb Z)$ for this primitive lattice.
A single-layer vertex operator $e^{i\ell\varphi^\ua}$, when allowed by the physical operator lattice, becomes
\beq\label{eq:app_general_layer_operator}
 e^{i\ell\varphi^\ua}
 =e^{i\ell\cosh\xi\,\widehat\varphi_+
      +i\ell\sinh\xi\,\widehat\varphi_-}.
\eeq
Thus a perturbation acting on one physical layer excites both
normal modes.  At the level of the derivative-only edge equations,
$\partial_t\Phi=V\partial_\phi\Phi$ up to spatial zero modes;
for $V=\bigl(\begin{smallmatrix}v&s\\-s&-v\end{smallmatrix}\bigr)$,
\beq\label{eq:app_general_cross_layer_dynamics}
 \partial_t\varphi^\da
 =-s\,\partial_\phi\varphi^\ua
  -v\,\partial_\phi\varphi^\da
\eeq
illustrates the induced dynamical response in the other layer when
$s\ne0$.  This observation should not be confused with a change
of a quantized bulk Hall coefficient.

Finally, the flat spin connection Abelian bulk action contains the
candidate background couplings of
\eqref{eq:phys_general_A_bulk} and
\eqref{eq:phys_general_A_charge_vector}.  At the level of a
\emph{formal local} real field-space transformation of the dynamical
Abelian one-forms, $\mathbf a=F\widehat{\mathbf a}$,
\beq\label{eq:app_general_source_transform}
 \mathsf K_Z\longmapsto F^T\mathsf K_ZF,\qquad
 t_q\longmapsto F^Tt_q,\qquad
 t_s\longmapsto F^Tt_s.
\eeq
Consequently, diagonalization of the \emph{edge} Hamiltonian does
not generally diagonalize the background couplings or the
$Z$-sector bulk matrix.  Moreover, $F\notin GL(2,\mathbb Z)$ is
not a primitive compact-gauge-field basis transformation.
On a locally flat patch, a compact group element $g_\i=e^{i\varphi^\i}$ gives
$a^\i=-i g_\i^{-1}dg_\i=d\varphi^\i$. Since
$d^2\varphi^\i=0$ locally, substituting this expression into
the bulk source term alone does not determine the gauged boundary
action.  A complete treatment of arbitrary backgrounds must retain
the required boundary contributions and gauge transformations.
For the opposite-sign branch with
$\beta_\ua=\beta_\da=\beta$,
$\mu_{1\da}=-\mu_{1\ua}$, and
$p=k\beta\mu_{1\ua}$, the source vectors are
$t_q=p(1,-1)^T$ and $t_s=p(1,1)^T$.
In the boost basis they become
\beq\label{eq:app_general_special_sources}
 B(\xi)^Tt_q=e^{-\xi}t_q,\qquad
 B(\xi)^Tt_s=e^{\xi}t_s.
\eeq
Both therefore have components along the two diagonal modes.
The physical charge and spin response coefficients are invariant
under a consistent field redefinition, while the way each
microscopic layer and source excites the collective modes is
interaction dependent.

\end{appendix}




\bibliographystyle{JHEP}
\bibliography{Draft}

@article{BacryCombeRichard1970,
    author  = {Bacry, H. and Combe, P. and Richard, J. L.},
    title   = {Group-theoretical analysis of elementary particles in an external electromagnetic field. I. The relativistic particle in a constant and uniform field},
    journal = {Nuovo Cim. A},
    volume  = {67},
    pages   = {267--299},
    year    = {1970},
    doi     = {10.1007/BF02725178}
}

@article{Schrader1972,
    author  = {Schrader, R.},
    title   = {The {Maxwell} group and the quantum theory of particles in classical homogeneous electromagnetic fields},
    journal = {Fortsch. Phys.},
    volume  = {20},
    pages   = {701--734},
    year    = {1972},
    doi     = {10.1002/prop.19720201202}
}

@article{CarocaConchaRodriguezSalgadoRebolledo2018,
    author        = {Caroca, Ricardo and Concha, Patrick and Rodr{\'i}guez, Evelyn and Salgado-Rebolledo, Patricio},
    title         = {Generalizing the $\mathfrak{bms}_3$ and 2D-conformal algebras by expanding the {Virasoro} algebra},
    journal       = {Eur. Phys. J. C},
    volume        = {78},
    number        = {3},
    pages         = {262},
    year          = {2018},
    doi           = {10.1140/epjc/s10052-018-5739-7},
    eprint        = {1707.07209},
    archivePrefix = {arXiv},
    primaryClass  = {hep-th}
}

@article{ConchaMerinoMiskovicRodriguezSalgadoRebolledoValdivia2018,
    author        = {Concha, Patrick and Merino, Nelson and Mi{\v{s}}kovi{\'c}, Olivera and Rodr{\'i}guez, Evelyn and Salgado-Rebolledo, Patricio and Valdivia, Omar},
    title         = {Asymptotic symmetries of three-dimensional {Chern-Simons} gravity for the {Maxwell} algebra},
    journal       = {JHEP},
    volume        = {10},
    pages         = {079},
    year          = {2018},
    doi           = {10.1007/JHEP10(2018)079},
    eprint        = {1805.08834},
    archivePrefix = {arXiv},
    primaryClass  = {hep-th}
}

@article{SalgadoRebolledo2019Maxwell,
    author        = {Salgado-Rebolledo, Patricio},
    title         = {The {Maxwell} group in $2+1$ dimensions and its infinite-dimensional enhancements},
    journal       = {JHEP},
    volume        = {10},
    pages         = {039},
    year          = {2019},
    doi           = {10.1007/JHEP10(2019)039},
    eprint        = {1905.09421},
    archivePrefix = {arXiv},
    primaryClass  = {hep-th}
}

@article{HofenstockSalgadoRebolledo2026,
    author        = {H{\"o}fenstock, Felix and Salgado-Rebolledo, Patricio},
    title         = {Boundary dynamics of {Maxwell}-invariant three-dimensional {Chern-Simons} gravity},
    journal       = {JHEP},
    volume        = {01},
    pages         = {022},
    year          = {2026},
    doi           = {10.1007/JHEP01(2026)022},
    eprint        = {2506.07651},
    archivePrefix = {arXiv},
    primaryClass  = {hep-th}
}

@article{Palumbo2017Maxwell,
    author = "Palumbo, Giandomenico",
    title = "{Geometric model of topological insulators from the Maxwell algebra}",
    eprint = "1610.04734",
    archivePrefix = "arXiv",
    primaryClass = "cond-mat.mes-hall",
    doi = "10.1016/j.aop.2017.08.018",
    journal = "Annals Phys.",
    volume = "386",
    pages = "15--24",
    year = "2017"
}

@article{Bhatia2026WenZee,
    author = "Bhatia, Aryan and Palumbo, Giandomenico and Hegde, Suraj S.",
    title = "{Wald entropy and Wen-Zee type gauge-curvature coupling in 2+1-dimensional gravity}",
    eprint = "2610.04476",
    archivePrefix = "arXiv",
    primaryClass = "hep-th",
    year = "2026"
}

@article{DurkaKowalskiGlikman2019,
    author        = {Durka, Remigiusz and Kowalski-Glikman, Jerzy},
    title         = {Resonant algebras in {Chern-Simons} model of topological insulators},
    journal       = {Phys. Lett. B},
    volume        = {795},
    pages         = {516--520},
    year          = {2019},
    doi           = {10.1016/j.physletb.2019.06.058},
    eprint        = {1906.02356},
    archivePrefix = {arXiv},
    primaryClass  = {hep-th}
}

@article{Bergshoeff2024HigherSpin,
    author = "Bergshoeff, Eric and Campoleoni, Andrea and Palumbo, Giandomenico and Salgado-Rebolledo, Patricio",
    title = "{Massive higher-spin fields in the fractional quantum Hall effect}",
    eprint = "2404.16013",
    archivePrefix = "arXiv",
    primaryClass = "cond-mat.str-el",
    doi = "10.1103/PhysRevB.110.235152",
    journal = "Phys. Rev. B",
    volume = "110",
    pages = "235152",
    year = "2024"
}

@article{Haldane2011,
    author = "Haldane, F. D. M.",
    title = "{Geometrical description of the fractional quantum Hall effect}",
    eprint = "1106.3375",
    archivePrefix = "arXiv",
    primaryClass = "cond-mat.mes-hall",
    doi = "10.1103/PhysRevLett.107.116801",
    journal = "Phys. Rev. Lett.",
    volume = "107",
    pages = "116801",
    year = "2011"
}

@article{Avron1995,
    author = "Avron, J. E. and Seiler, R. and Zograf, P. G.",
    title = "{Viscosity of quantum Hall fluids}",
    eprint = "cond-mat/9502011",
    archivePrefix = "arXiv",
    doi = "10.1103/PhysRevLett.75.697",
    journal = "Phys. Rev. Lett.",
    volume = "75",
    pages = "697--700",
    year = "1995"
}

@article{Read2009,
    author = "Read, N.",
    title = "{Non-Abelian adiabatic statistics and Hall viscosity in quantum Hall states and $p_x+ip_y$ paired superfluids}",
    eprint = "0805.2507",
    archivePrefix = "arXiv",
    primaryClass = "cond-mat.mes-hall",
    doi = "10.1103/PhysRevB.79.045308",
    journal = "Phys. Rev. B",
    volume = "79",
    pages = "045308",
    year = "2009"
}

@article{HoyosSon2012,
    author = "Hoyos, Carlos and Son, Dam Thanh",
    title = "{Hall viscosity and electromagnetic response}",
    eprint = "1109.2651",
    archivePrefix = "arXiv",
    primaryClass = "cond-mat.mes-hall",
    doi = "10.1103/PhysRevLett.108.066805",
    journal = "Phys. Rev. Lett.",
    volume = "108",
    pages = "066805",
    year = "2012"
}

@article{Son2013NewtonCartan,
    author = "Son, Dam Thanh",
    title = "{Newton-Cartan geometry and the quantum Hall effect}",
    eprint = "1306.0638",
    archivePrefix = "arXiv",
    primaryClass = "cond-mat.mes-hall",
    doi = "10.1063/10.0035975",
    journal = "Low Temp. Phys.",
    volume = "51",
    pages = "384--391",
    year = "2025"
}

@article{Gromov2015,
    author = "Gromov, Andrey and Cho, Gil Young and You, Yizhi and Abanov, Alexander G. and Fradkin, Eduardo",
    title = "{Framing anomaly in the effective theory of the fractional quantum Hall effect}",
    eprint = "1410.6812",
    archivePrefix = "arXiv",
    primaryClass = "cond-mat.str-el",
    doi = "10.1103/PhysRevLett.114.016805",
    journal = "Phys. Rev. Lett.",
    volume = "114",
    pages = "016805",
    year = "2015"
}

@article{GromovSon2017,
    author = "Gromov, Andrey and Son, Dam Thanh",
    title = "{Bimetric theory of fractional quantum Hall states}",
    eprint = "1705.06739",
    archivePrefix = "arXiv",
    primaryClass = "cond-mat.str-el",
    doi = "10.1103/PhysRevX.7.041032",
    journal = "Phys. Rev. X",
    volume = "7",
    pages = "041032",
    year = "2017"
}

@article{Witten:1988hf,
    author = "Witten, Edward",
    editor = "Mitra, Asoke N.",
    title = "{Quantum Field Theory and the Jones Polynomial}",
    reportNumber = "IASSNS-HEP-88-33",
    doi = "10.1007/BF01217730",
    journal = "Commun. Math. Phys.",
    volume = "121",
    pages = "351--399",
    year = "1989"
}

@article{Coussaert1995,
    author = "Coussaert, Oliver and Henneaux, Marc and van Driel, Peter",
    title = "{The asymptotic dynamics of three-dimensional Einstein gravity with a negative cosmological constant}",
    eprint = "gr-qc/9506019",
    archivePrefix = "arXiv",
    doi = "10.1088/0264-9381/12/12/012",
    journal = "Class. Quant. Grav.",
    volume = "12",
    pages = "2961--2966",
    year = "1995"
}

@article{Wen:1990se,
    author = "Wen, X. G.",
    title = "{Chiral Luttinger Liquid and the Edge Excitations in the Fractional Quantum Hall States}",
    reportNumber = "IASSNS-HEP-90-14",
    doi = "10.1103/PhysRevB.41.12838",
    journal = "Phys. Rev. B",
    volume = "41",
    pages = "12838--12844",
    year = "1990"
}

@article{Wen:1992uk,
    author = "Wen, X. G. and Zee, A.",
    title = "{A Classification of Abelian quantum Hall states and matrix formulation of topological fluids}",
    reportNumber = "NSF-ITP-92-10",
    doi = "10.1103/PhysRevB.46.2290",
    journal = "Phys. Rev. B",
    volume = "46",
    pages = "2290--2301",
    year = "1992"
}

@article{BernevigZhang2006,
    author = "Bernevig, B. Andrei and Zhang, Shou-Cheng",
    title = "{Quantum spin Hall effect}",
    eprint = "cond-mat/0504147",
    archivePrefix = "arXiv",
    doi = "10.1103/PhysRevLett.96.106802",
    journal = "Phys. Rev. Lett.",
    volume = "96",
    pages = "106802",
    year = "2006"
}

@article{LevinStern2009,
    author = "Levin, Michael and Stern, Ady",
    title = "{Fractional topological insulators}",
    eprint = "0906.2769",
    archivePrefix = "arXiv",
    primaryClass = "cond-mat.mes-hall",
    doi = "10.1103/PhysRevLett.103.196803",
    journal = "Phys. Rev. Lett.",
    volume = "103",
    pages = "196803",
    year = "2009"
}

@article{Kang2024,
    author = "Kang, Kaifei and Shen, Bowen and Qiu, Yichen and Zeng, Yihang and Xia, Zhengchao and Watanabe, Kenji and Taniguchi, Takashi and Shan, Jie and Mak, Kin Fai",
    title = "{Evidence of the fractional quantum spin Hall effect in moir\'e MoTe$_2$}",
    eprint = "2402.03294",
    archivePrefix = "arXiv",
    primaryClass = "cond-mat.mes-hall",
    doi = "10.1038/s41586-024-07214-5",
    journal = "Nature",
    volume = "628",
    pages = "522--526",
    year = "2024"
}

@article{KaneFisherPolchinski1994,
    author = "Kane, C. L. and Fisher, Matthew P. A. and Polchinski, J.",
    title = "{Randomness at the edge: Theory of quantum Hall transport at filling $\nu=2/3$}",
    eprint = "cond-mat/9402108",
    archivePrefix = "arXiv",
    doi = "10.1103/PhysRevLett.72.4129",
    journal = "Phys. Rev. Lett.",
    volume = "72",
    pages = "4129--4132",
    year = "1994"
}

@article{WuBernevigZhang2006,
    author = "Wu, Congjun and Bernevig, B. Andrei and Zhang, Shou-Cheng",
    title = "{Helical liquid and the edge of quantum spin Hall systems}",
    eprint = "cond-mat/0508273",
    archivePrefix = "arXiv",
    doi = "10.1103/PhysRevLett.96.106401",
    journal = "Phys. Rev. Lett.",
    volume = "96",
    pages = "106401",
    year = "2006"
}

@article{XuMoore2006,
    author = "Xu, Cenke and Moore, J. E.",
    title = "{Stability of the quantum spin Hall effect: Effects of interactions, disorder, and $\mathbb{Z}_2$ topology}",
    eprint = "cond-mat/0508291",
    archivePrefix = "arXiv",
    doi = "10.1103/PhysRevB.73.045322",
    journal = "Phys. Rev. B",
    volume = "73",
    pages = "045322",
    year = "2006"
}

@article{Marzuoli2012,
    author = "Marzuoli, Annalisa and Palumbo, Giandomenico",
    title = "{BF-theory in graphene: a route toward topological quantum computing?}",
    eprint = "1111.1593",
    archivePrefix = "arXiv",
    primaryClass = "quant-ph",
    doi = "10.1209/0295-5075/99/10002",
    journal = "EPL",
    volume = "99",
    pages = "10002",
    year = "2012"
}

@article{Menezes2017,
    author = "Menezes, Nat\'alia and Palumbo, Giandomenico and Morais Smith, Cristiane",
    title = "{Conformal QED in two-dimensional topological insulators}",
    eprint = "1609.05577",
    archivePrefix = "arXiv",
    primaryClass = "cond-mat.mes-hall",
    doi = "10.1038/s41598-017-14635-y",
    journal = "Sci. Rep.",
    volume = "7",
    pages = "14175",
    year = "2017"
}

@article{Moore,
title = {Nonabelions in the fractional quantum hall effect},
journal = {Nuclear Physics B},
volume = {360},
number = {2},
pages = {362-396},
year = {1991},
issn = {0550-3213},
doi = {https://doi.org/10.1016/0550-3213(91)90407-O},
url = {https://www.sciencedirect.com/science/article/pii/055032139190407O},
author = {Gregory Moore and Nicholas Read}
}

@article{Cappelli2015,
doi = {10.1088/1751-8113/48/10/105404},
url = {https://dx.doi.org/10.1088/1751-8113/48/10/105404},
year = {2015},
month = {feb},
publisher = {IOP Publishing},
volume = {48},
number = {10},
pages = {105404},
author = {Andrea Cappelli and Enrico Randellini},
title = {Stability of topological insulators with non-Abelian edge excitations},
journal = {Journal of Physics A: Mathematical and Theoretical}
}

@article{Eisenstein,
   author = "Eisenstein, J.P.",
   title = "Exciton Condensation in Bilayer Quantum Hall Systems", 
   journal= "Annual Review of Condensed Matter Physics",
   year = "2014",
   volume = "5",
   number = "Volume 5, 2014",
   pages = "159-181",
   doi = "https://doi.org/10.1146/annurev-conmatphys-031113-133832",
   url = "https://www.annualreviews.org/content/journals/10.1146/annurev-conmatphys-031113-133832",
   publisher = "Annual Reviews",
   issn = "1947-5462",
   type = "Journal Article",
  }

@article{Yang2,
  title = {Dipolar Excitons, Spontaneous Phase Coherence, and Superfluid-Insulator Transition in Bilayer Quantum Hall Systems at $\mathit{\ensuremath{\nu}}\phantom{\rule{0ex}{0ex}}=\phantom{\rule{0ex}{0ex}}1$},
  author = {Yang, Kun},
  journal = {Phys. Rev. Lett.},
  volume = {87},
  issue = {5},
  pages = {056802},
  numpages = {4},
  year = {2001},
  month = {Jul},
  publisher = {American Physical Society},
  doi = {10.1103/PhysRevLett.87.056802},
  url = {https://link.aps.org/doi/10.1103/PhysRevLett.87.056802}
}

@article{West,
  title = {Precursors to Exciton Condensation in Quantum Hall Bilayers},
  author = {Eisenstein, J. P. and Pfeiffer, L. N. and West, K. W.},
  journal = {Phys. Rev. Lett.},
  volume = {123},
  issue = {6},
  pages = {066802},
  numpages = {5},
  year = {2019},
  month = {Aug},
  publisher = {American Physical Society},
  doi = {10.1103/PhysRevLett.123.066802},
  url = {https://link.aps.org/doi/10.1103/PhysRevLett.123.066802}
}

@article{Yang,
  title = {Realization of Supersymmetry and Its Spontaneous Breaking in Quantum Hall Edges},
  author = {Ma, Ken K. W. and Wang, Ruojun and Yang, Kun},
  journal = {Phys. Rev. Lett.},
  volume = {126},
  issue = {20},
  pages = {206801},
  numpages = {7},
  year = {2021},
  month = {May},
  publisher = {American Physical Society},
  doi = {10.1103/PhysRevLett.126.206801},
  url = {https://link.aps.org/doi/10.1103/PhysRevLett.126.206801}
}

@article{Kane,
  title = {Colloquium: Topological insulators},
  author = {Hasan, M. Z. and Kane, C. L.},
  journal = {Rev. Mod. Phys.},
  volume = {82},
  issue = {4},
  pages = {3045--3067},
  numpages = {0},
  year = {2010},
  month = {Nov},
  publisher = {American Physical Society},
  eprint = "1002.3895",
  archivePrefix = "arXiv",
  primaryClass = "cond-mat.mes-hall",
  doi = {10.1103/RevModPhys.82.3045},
  url = {https://link.aps.org/doi/10.1103/RevModPhys.82.3045}
}

@article{Qi:2010qag,
    author = "Qi, Xiao Liang and Zhang, Shou Cheng",
    title = "{Topological insulators and superconductors}",
    eprint = "1008.2026",
    archivePrefix = "arXiv",
    primaryClass = "cond-mat.mes-hall",
    doi = "10.1103/RevModPhys.83.1057",
    journal = "Rev. Mod. Phys.",
    volume = "83",
    number = "4",
    pages = "1057--1110",
    year = "2011"
}

@article{Zhu:2018cio,
    author = "Zhu, Zheng and Jian, Shao-Kai and Sheng, D. N.",
    title = "{Exciton condensation in quantum Hall bilayers at total filling $\nu_T=5$}",
    eprint = "1809.02679",
    archivePrefix = "arXiv",
    primaryClass = "cond-mat.str-el",
    doi = "10.1103/PhysRevB.99.201108",
    journal = "Phys. Rev. B",
    volume = "99",
    number = "20",
    pages = "201108",
    year = "2019"
}

@article{Wen:1992ej,
    author = "Wen, X. G. and Zee, A.",
    title = "{Shift and spin vector: New topological quantum numbers for the Hall fluids}",
    reportNumber = "NSF-ITP-92-20",
    doi = "10.1103/PhysRevLett.69.953",
    journal = "Phys. Rev. Lett.",
    volume = "69",
    pages = "953--956",
    year = "1992",
    note = "[Erratum: Phys.Rev.Lett. 69, 3000 (1992)]"
}

@article{Wen:1995qn,
    author = "Wen, Xiao-Gang",
    title = "{Topological orders and edge excitations in fractional quantum Hall states}",
    eprint = "cond-mat/9506066",
    archivePrefix = "arXiv",
    reportNumber = "PRINT-95-148 (MIT)",
    doi = "10.1080/00018739500101566",
    journal = "Adv. Phys.",
    volume = "44",
    number = "5",
    pages = "405--473",
    year = "1995"
}

@article{Salgado-Rebolledo:2021nfj,
    author = "Salgado-Rebolledo, Patricio and Palumbo, Giandomenico",
    title = "{Nonrelativistic supergeometry in the Moore-Read fractional quantum Hall state}",
    eprint = "2112.14339",
    archivePrefix = "arXiv",
    primaryClass = "cond-mat.mes-hall",
    reportNumber = "DIAS-STP-21-18",
    doi = "10.1103/PhysRevD.106.065020",
    journal = "Phys. Rev. D",
    volume = "106",
    number = "6",
    pages = "065020",
    year = "2022"
}

@article{Nguyen:2022khy,
    author = "Nguyen, Dung Xuan and Prabhu, Kartik and Balram, Ajit C. and Gromov, Andrey",
    title = "{Supergravity model of the Haldane-Rezayi fractional quantum Hall state}",
    eprint = "2212.00686",
    archivePrefix = "arXiv",
    primaryClass = "cond-mat.str-el",
    doi = "10.1103/PhysRevB.107.125119",
    journal = "Phys. Rev. B",
    volume = "107",
    number = "12",
    pages = "125119",
    year = "2023"
}

@article{FigueroaOFarrillStanciu2000,
    author        = {Figueroa-O'Farrill, J. M. and Stanciu, S.},
    title         = {More {D-branes} in the {Nappi-Witten} background},
    journal       = {JHEP},
    volume        = {01},
    pages         = {024},
    year          = {2000},
    doi           = {10.1088/1126-6708/2000/01/024},
    eprint        = {hep-th/9909164},
    archivePrefix = {arXiv}
}

@article{Salgado-Rebolledo:2021wtf,
    author = "Salgado-Rebolledo, Patricio and Palumbo, Giandomenico",
    title = "{Extended Nappi-Witten Geometry for the Fractional Quantum Hall Effect}",
    eprint = "2102.03886",
    archivePrefix = "arXiv",
    primaryClass = "cond-mat.mes-hall",
    reportNumber = "DIAS-STP-21-03",
    doi = "10.1103/PhysRevD.103.125006",
    journal = "Phys. Rev. D",
    volume = "103",
    pages = "125006",
    year = "2021"
}

@article{May-Mann2024,
  title = {Theory of half-integer fractional quantum spin Hall edges},
  author = {May-Mann, Julian and Stern, Ady and Devakul, Trithep},
  eprint = "2403.03964",
  archivePrefix = "arXiv",
  primaryClass = "cond-mat.mes-hall",
  journal = {Phys. Rev. B},
  volume = {111},
  issue = {20},
  pages = {L201111},
  numpages = {7},
  year = {2025},
  month = {May},
  publisher = {American Physical Society},
  doi = {10.1103/PhysRevB.111.L201111},
  url = {https://link.aps.org/doi/10.1103/PhysRevB.111.L201111}
}

@article{Santos_2011,
   title={Time-reversal symmetric hierarchy of fractional incompressible liquids},
   eprint = "1108.2440",
  archivePrefix = "arXiv",
  primaryClass = "cond-mat.str-el",
   volume={84},
   ISSN={1550-235X},
   url={http://dx.doi.org/10.1103/PhysRevB.84.165138},
   DOI={10.1103/physrevb.84.165138},
   number={16},
   journal={Physical Review B},
   publisher={American Physical Society (APS)},
   author={Santos, Luiz and Neupert, Titus and Ryu, Shinsei and Chamon, Claudio and Mudry, Christopher},
   year={2011},
   month=Oct }

@article{Henneaux:2019sjx,
    author = "Henneaux, Marc and Merbis, Wout and Ranjbar, Arash",
    title = "{Asymptotic dynamics of AdS$_3$ gravity with two asymptotic regions}",
    eprint = "1912.09465",
    archivePrefix = "arXiv",
    primaryClass = "hep-th",
    doi = "10.1007/JHEP03(2020)064",
    journal = "JHEP",
    volume = "03",
    pages = "064",
    year = "2020"
}

@article{Elitzur:1989nr,
    author = "Elitzur, Shmuel and Moore, Gregory W. and Schwimmer, Adam and Seiberg, Nathan",
    title = "{Remarks on the Canonical Quantization of the Chern-Simons-Witten Theory}",
    reportNumber = "IASSNS-HEP-89/20",
    doi = "10.1016/0550-3213(89)90436-7",
    journal = "Nucl. Phys. B",
    volume = "326",
    pages = "108--134",
    year = "1989"
}

@article{Ebert:2024zwv,
    author = "Ebert, Stephen and Ferko, Christian and Martin, Cian Luke and Tartaglino-Mazzucchelli, Gabriele",
    title = "{Flows in the space of interacting chiral boson theories}",
    eprint = "2403.18242",
    archivePrefix = "arXiv",
    primaryClass = "hep-th",
    doi = "10.1103/PhysRevD.110.046005",
    journal = "Phys. Rev. D",
    volume = "110",
    number = "4",
    pages = "046005",
    year = "2024"
}

@article{Wen:1992vi,
    author = "Wen, Xiao-Gang",
    title = "{Theory of the edge states in fractional quantum Hall effects}",
    doi = "10.1142/S0217979292000840",
    journal = "Int. J. Mod. Phys. B",
    volume = "6",
    pages = "1711--1762",
    year = "1992"
}

@article{Floreanini:1987as,
    author = "Floreanini, R. and Jackiw, R.",
    title = "{Selfdual Fields as Charge Density Solitons}",
    reportNumber = "MIT-CTP-1512",
    doi = "10.1103/PhysRevLett.59.1873",
    journal = "Phys. Rev. Lett.",
    volume = "59",
    pages = "1873",
    year = "1987"
}

@inproceedings{Tong:2016kpv,
    author = "Tong, David",
    title = "{Lectures on the Quantum Hall Effect}",
    eprint = "1606.06687",
    archivePrefix = "arXiv",
    primaryClass = "hep-th",
    month = "6",
    year = "2016"
}

@article{Arouca:2022psl,
    author = "Arouca, Rodrigo and Cappelli, Andrea and Hansson, T. H.",
    title = "{Quantum Field Theory Anomalies in Condensed Matter Physics}",
    eprint = "2204.02158",
    archivePrefix = "arXiv",
    primaryClass = "cond-mat.str-el",
    doi = "10.21468/SciPostPhysLectNotes.62",
    journal = "SciPost Phys. Lect. Notes",
    volume = "62",
    pages = "1",
    year = "2022"
}

@article{BradlynRead2015,
    author        = {Bradlyn, Barry and Read, N.},
    title         = {Low-Energy Effective Theory in the Bulk for Transport in a Topological Phase},
    journal       = {Phys. Rev. B},
    volume        = {91},
    pages         = {125303},
    year          = {2015},
    doi           = {10.1103/PhysRevB.91.125303},
    eprint        = {1407.2911},
    archivePrefix = {arXiv}
}

@article{Gromov2016Boundary,
    author        = {Gromov, Andrey and Jensen, Kristan and Abanov, Alexander G.},
    title         = {Boundary Effective Action for Quantum Hall States},
    journal       = {Phys. Rev. Lett.},
    volume        = {116},
    pages         = {126802},
    year          = {2016},
    doi           = {10.1103/PhysRevLett.116.126802},
    eprint        = {1506.07171},
    archivePrefix = {arXiv}
}

@article{Moroz2015Galilean,
    author        = {Moroz, Sergej and Hoyos, Carlos and Radzihovsky, Leo},
    title         = {Galilean Invariance at Quantum Hall Edge},
    journal       = {Phys. Rev. B},
    volume        = {91},
    pages         = {195409},
    year          = {2015},
    doi           = {10.1103/PhysRevB.91.195409},
    eprint        = {1502.00667},
    archivePrefix = {arXiv}
}

@article{DijkgraafWitten1990,
    author        = {Dijkgraaf, Robbert and Witten, Edward},
    title         = {Topological Gauge Theories and Group Cohomology},
    journal       = {Commun. Math. Phys.},
    volume        = {129},
    pages         = {393--429},
    year          = {1990},
    doi           = {10.1007/BF02096988}
}

@article{LevinStern2012,
    author        = {Levin, Michael and Stern, Ady},
    title         = {Classification and Analysis of Two-Dimensional Abelian Fractional Topological Insulators},
    journal       = {Phys. Rev. B},
    volume        = {86},
    pages         = {115131},
    year          = {2012},
    doi           = {10.1103/PhysRevB.86.115131},
    eprint        = {1205.1244},
    archivePrefix = {arXiv}
}

@article{Barlas2018,
    author        = {Barlas, Yafis},
    title         = {Counterpropagating Fractional Hall States in Mirror-Symmetric Dirac Semimetals},
    journal       = {Phys. Rev. Lett.},
    volume        = {121},
    pages         = {066602},
    year          = {2018},
    doi           = {10.1103/PhysRevLett.121.066602},
    eprint        = {1711.05727},
    archivePrefix = {arXiv}
}

@article{SanchezYamagishi2017,
    author        = {Sanchez-Yamagishi, Javier D. and Luo, Jason Y. and Young, Andrea F. and Hunt, Benjamin M. and Watanabe, Kenji and Taniguchi, Takashi and Ashoori, Raymond C. and Jarillo-Herrero, Pablo},
    title         = {Helical Edge States and Fractional Quantum Hall Effect in a Graphene Electron--Hole Bilayer},
    journal       = {Nature Nanotechnology},
    volume        = {12},
    pages         = {118--122},
    year          = {2017},
    doi           = {10.1038/nnano.2016.214},
    eprint        = {1602.06815},
    archivePrefix = {arXiv}
}

@article{Repellin2018,
    author        = {Repellin, C{\'e}cile and Cook, Ashley M. and Neupert, Titus and Regnault, Nicolas},
    title         = {Numerical Investigation of Gapped Edge States in Fractional Quantum Hall-Superconductor Heterostructures},
    journal       = {npj Quantum Mater.},
    volume        = {3},
    pages         = {14},
    year          = {2018},
    doi           = {10.1038/s41535-018-0085-4},
    eprint        = {1707.08579},
    archivePrefix = {arXiv}
}

@article{SenthilLevin2013,
    author        = {Senthil, T. and Levin, Michael},
    title         = {Integer Quantum Hall Effect for Bosons},
    journal       = {Phys. Rev. Lett.},
    volume        = {110},
    pages         = {046801},
    year          = {2013},
    doi           = {10.1103/PhysRevLett.110.046801},
    eprint        = {1206.1604},
    archivePrefix = {arXiv}
}

@article{NaudPryadkoSondhi2000,
    author        = {Naud, J. D. and Pryadko, Leonid P. and Sondhi, S. L.},
    title         = {Quantum Hall Bilayers and the Chiral {Sine-Gordon} Equation},
    journal       = {Nucl. Phys. B},
    volume        = {565},
    number        = {3},
    pages         = {572--610},
    year          = {2000},
    doi           = {10.1016/S0550-3213(99)00658-6},
    eprint        = {cond-mat/9908188},
    archivePrefix = {arXiv}
}

@article{NaudPryadkoSondhi2001,
    author        = {Naud, J. D. and Pryadko, L. P. and Sondhi, S. L.},
    title         = {Edge Dynamics in Quantum Hall Bilayers: Exact Results with Disorder and Parallel Fields},
    journal       = {Phys. Rev. B},
    volume        = {63},
    pages         = {115301},
    year          = {2001},
    doi           = {10.1103/PhysRevB.63.115301},
    eprint        = {cond-mat/0006173},
    archivePrefix = {arXiv}
}

@article{LiuLiFeldman2026,
    author        = {Liu, Hongquan and Li, J. I. A. and Feldman, D. E.},
    title         = {Probing Bilayer Topological Order with Layer-Resolved Transport},
    journal       = {Phys. Rev. Lett.},
    volume        = {137},
    pages         = {216601},
    year          = {2026},
    doi           = {10.1103/fd6s-x6k3},
    eprint        = {2604.19955},
    archivePrefix = {arXiv}
}

@article{ZhuLiuHaldaneSheng2016,
    author        = {Zhu, W. and Liu, Zhao and Haldane, F. D. M. and Sheng, D. N.},
    title         = {Fractional Quantum Hall Bilayers at Half Filling: Tunneling-Driven Non-Abelian Phase},
    journal       = {Phys. Rev. B},
    volume        = {94},
    pages         = {245147},
    year          = {2016},
    doi           = {10.1103/PhysRevB.94.245147},
    eprint        = {1608.07761},
    archivePrefix = {arXiv}
}

@article{NomuraYoshioka1999,
    author        = {Nomura, Kentaro and Yoshioka, Daijiro},
    title         = {{QHE} of Bilayer Systems in the Presence of Tunneling --- {$\nu=1/q$} Case ---},
    journal       = {J. Phys. Soc. Jpn.},
    volume        = {68},
    number        = {8},
    pages         = {2502--2505},
    year          = {1999},
    doi           = {10.1143/JPSJ.68.2502},
    eprint        = {cond-mat/9904192},
    archivePrefix = {arXiv}
}

@article{Orgad2007,
    author        = {Orgad, D.},
    title         = {Tomonaga-Luttinger Model and the Chern-Simons Theory for the Edges of Multilayer Fractional Quantum Hall Systems},
    journal       = {Phys. Rev. B},
    volume        = {75},
    pages         = {035301},
    year          = {2007},
    doi           = {10.1103/PhysRevB.75.035301},
    eprint        = {cond-mat/0607796},
    archivePrefix = {arXiv}
}

@article{PapageorgiouSchroers2009,
    author        = {Papageorgiou, G. and Schroers, B. J.},
    title         = {A {Chern-Simons} approach to Galilean quantum gravity in $2+1$ dimensions},
    journal       = {JHEP},
    volume        = {11},
    pages         = {009},
    year          = {2009},
    doi           = {10.1088/1126-6708/2009/11/009},
    eprint        = {0907.2880},
    archivePrefix = {arXiv},
    primaryClass  = {hep-th}
}

@article{PapageorgiouSchroers2010,
    author        = {Papageorgiou, G. and Schroers, B. J.},
    title         = {Galilean quantum gravity with cosmological constant and the extended $q$-Heisenberg algebra},
    journal       = {JHEP},
    volume        = {11},
    pages         = {020},
    year          = {2010},
    doi           = {10.1007/JHEP11(2010)020},
    eprint        = {1008.0279},
    archivePrefix = {arXiv},
    primaryClass  = {hep-th}
}

@article{HartongLeiObers2016,
    author        = {Hartong, Jelle and Lei, Yang and Obers, Niels A.},
    title         = {Nonrelativistic {Chern-Simons} theories and three-dimensional {Ho\v{r}ava-Lifshitz} gravity},
    journal       = {Phys. Rev. D},
    volume        = {94},
    number        = {6},
    pages         = {065027},
    year          = {2016},
    doi           = {10.1103/PhysRevD.94.065027},
    eprint        = {1604.08054},
    archivePrefix = {arXiv},
    primaryClass  = {hep-th}
}

@article{NappiWitten1993,
    author = "Nappi, Chiara R. and Witten, Edward",
    title = "{Wess-Zumino-Witten model based on a nonsemisimple group}",
    eprint = "hep-th/9310112",
    archivePrefix = "arXiv",
    doi = "10.1103/PhysRevLett.71.3751",
    journal = "Phys. Rev. Lett.",
    volume = "71",
    pages = "3751--3753",
    year = "1993"
}

@article{AlvarezGomisKamimuraPlyushchay2007,
    author        = {Alvarez, Pedro D. and Gomis, Joaquim and Kamimura, Kiyoshi and Plyushchay, Mikhail S.},
    title         = {$(2+1)$D Exotic {Newton-Hooke} Symmetry, Duality and Projective Phase},
    journal       = {Annals Phys.},
    volume        = {322},
    pages         = {1556--1586},
    year          = {2007},
    doi           = {10.1016/j.aop.2007.03.002},
    eprint        = {hep-th/0702014},
    archivePrefix = {arXiv}
}

@article{AlvarezGomisKamimuraPlyushchay2008,
    author        = {Alvarez, Pedro D. and Gomis, Joaquim and Kamimura, Kiyoshi and Plyushchay, Mikhail S.},
    title         = {Anisotropic harmonic oscillator, non-commutative {Landau} problem and exotic {Newton-Hooke} symmetry},
    journal       = {Phys. Lett. B},
    volume        = {659},
    pages         = {906--912},
    year          = {2008},
    doi           = {10.1016/j.physletb.2007.12.016},
    eprint        = {0711.2644},
    archivePrefix = {arXiv},
    primaryClass  = {hep-th}
}

@article{JoungLi2018,
    author        = {Joung, Euihun and Li, Wenliang},
    title         = {Nonrelativistic limits of colored gravity in three dimensions},
    journal       = {Phys. Rev. D},
    volume        = {97},
    number        = {10},
    pages         = {105020},
    year          = {2018},
    doi           = {10.1103/PhysRevD.97.105020},
    eprint        = {1801.10143},
    archivePrefix = {arXiv},
    primaryClass  = {hep-th}
}

@article{HartongLeiObersOling2018,
    author        = {Hartong, Jelle and Lei, Yang and Obers, Niels and Oling, Gerben},
    title         = {Zooming in on {AdS$_3$/CFT$_2$} near a {BPS} bound},
    journal       = {JHEP},
    volume        = {05},
    pages         = {016},
    year          = {2018},
    doi           = {10.1007/JHEP05(2018)016},
    eprint        = {1712.05794},
    archivePrefix = {arXiv},
    primaryClass  = {hep-th}
}

@article{PenafielSalgadoRebolledo2019,
    author        = {Pe{\~n}afiel, Diego M. and Salgado-Rebolledo, Patricio},
    title         = {Non-relativistic symmetries in three space-time dimensions and the {Nappi-Witten} algebra},
    journal       = {Phys. Lett. B},
    volume        = {798},
    pages         = {135005},
    year          = {2019},
    doi           = {10.1016/j.physletb.2019.135005},
    eprint        = {1906.02161},
    archivePrefix = {arXiv},
    primaryClass  = {hep-th}
}

@article{ConchaRodriguez2019,
    author        = {Concha, Patrick and Rodr{\'i}guez, Evelyn},
    title         = {Non-relativistic gravity theory based on an enlargement of the extended {Bargmann} algebra},
    journal       = {JHEP},
    volume        = {07},
    pages         = {085},
    year          = {2019},
    doi           = {10.1007/JHEP07(2019)085},
    eprint        = {1906.00086},
    archivePrefix = {arXiv},
    primaryClass  = {hep-th}
}

@article{ConchaIpinzaRaveraRodriguez2021,
    author        = {Concha, Patrick and Ipinza, Marcelo and Ravera, Lucrezia and Rodr{\'i}guez, Evelyn},
    title         = {Non-relativistic three-dimensional supergravity theories and semigroup expansion method},
    journal       = {JHEP},
    volume        = {02},
    pages         = {094},
    year          = {2021},
    doi           = {10.1007/JHEP02(2021)094},
    eprint        = {2010.01216},
    archivePrefix = {arXiv},
    primaryClass  = {hep-th}
}

@article{AvilesFuentealbaHidalgoRodriguez2026,
    author = "Avil{\'e}s, Luis and Fuentealba, Oscar and Hidalgo, Diego and Rodr{\'\i}guez, Pablo",
    title = "{Asymptotic structure of Galilean AdS$_3$ gravity}",
    eprint = "2612.17148",
    archivePrefix = "arXiv",
    primaryClass = "hep-th",
    month = "12",
    year = "2026"
}

@article{Fukuda:2001jd,
    author = "Fukuda, Takeshi and Hosomichi, Kazuo",
    title = "{Three-point functions in sine-Liouville theory}",
    eprint = "hep-th/0105217",
    archivePrefix = "arXiv",
    reportNumber = "YITP-01-43",
    doi = "10.1088/1126-6708/2001/09/003",
    journal = "JHEP",
    volume = "09",
    pages = "003",
    year = "2001"
}

@article{Kazakov:2000pm,
    author = "Kazakov, Vladimir and Kostov, Ivan K. and Kutasov, David",
    title = "{A Matrix model for the two-dimensional black hole}",
    eprint = "hep-th/0101011",
    archivePrefix = "arXiv",
    reportNumber = "SACLAY-SPH-T-00-123, LPTHENS-00-32, EFI-2000-29",
    doi = "10.1016/S0550-3213(01)00606-X",
    journal = "Nucl. Phys. B",
    volume = "622",
    pages = "141--188",
    year = "2002"
}

@article{Giveon:2001up,
    author = "Giveon, Amit and Kutasov, David",
    title = "{Notes on AdS(3)}",
    eprint = "hep-th/0106004",
    archivePrefix = "arXiv",
    reportNumber = "RI-5-01, EFI-01-19",
    doi = "10.1016/S0550-3213(01)00573-9",
    journal = "Nucl. Phys. B",
    volume = "621",
    pages = "303--336",
    year = "2002"
}

@article{Hori:2001ax,
    author = "Hori, Kentaro and Kapustin, Anton",
    title = "{Duality of the fermionic 2-D black hole and N=2 liouville theory as mirror symmetry}",
    eprint = "hep-th/0104202",
    archivePrefix = "arXiv",
    reportNumber = "HUTP-01-A019",
    doi = "10.1088/1126-6708/2001/08/045",
    journal = "JHEP",
    volume = "08",
    pages = "045",
    year = "2001"
}

@article{Fateev:2017vup,
    author = "Fateev, Vladimir A.",
    title = "{Integrable Deformations of Sine-Liouville Conformal Field Theory and Duality}",
    eprint = "1705.06424",
    archivePrefix = "arXiv",
    primaryClass = "hep-th",
    doi = "10.3842/SIGMA.2017.080",
    journal = "SIGMA",
    volume = "13",
    pages = "080",
    year = "2017"
}

@article{Hsu:1992cm,
    author = "Hsu, Edward and Kutasov, David",
    title = "{The Gravitational sine-Gordon model}",
    eprint = "hep-th/9212023",
    archivePrefix = "arXiv",
    reportNumber = "PUPT-1357",
    doi = "10.1016/0550-3213(93)90668-F",
    journal = "Nucl. Phys. B",
    volume = "396",
    pages = "693--707",
    year = "1993"
}
\end{document}